\documentclass[aps,prl,reprint,twocolumn,nofootinbib,longbibliography,floatfix]{revtex4-2}
\usepackage[T1]{fontenc}
\usepackage{lmodern}
\usepackage{amsmath,amssymb,bm,graphicx,mathtools,dcolumn,booktabs}
\usepackage[dvipsnames]{xcolor}
\usepackage[colorlinks=true]{hyperref}
\definecolor{linkcolor}{RGB}{140,28,52}
\hypersetup{allcolors=linkcolor}

\graphicspath{{figures_v8/}}

\newcommand{\ket}[1]{|#1\rangle}

\begin{document}

\title{Entanglement crossover at the merging of imaginary Dirac points}

\author{Francisco Salvado-Dias}
\author{Federico Roccati}
\affiliation{Quantum Theory Group, Dipartimento di Fisica e Chimica -- Emilio Segr\`e, Universit\`a degli Studi di Palermo, I-90123 Palermo, Italy}

\date{\today}

\begin{abstract}
Free fermions with loss, post-selected on the absence of quantum jumps,
can reach steady states whose entanglement grows logarithmically with subsystem
size. The logarithm stems from imaginary Dirac points, where only the decay
rates of two bands cross. When two such points merge and annihilate in a
sawtooth chain, the coefficient of the logarithm drops abruptly to zero, while
the entropy of a finite subsystem is a crossover function of its size times
their momentum separation, set by the overlap of the exchanged Bloch states.
We derive it from the sine kernel and confirm it numerically.
\end{abstract}

\maketitle

The entanglement entropy of a subsystem of size $\ell$ diagnoses criticality in one-dimensional quantum matter. In gapped ground states,
it tends to a constant as $\ell$ increases (area law), whereas at conformally invariant critical points it grows as $(c/3)\ln\ell$, with $c$ the central charge~\cite{holzheyGeometricRenormalizedEntropy1994,vidalEntanglementQuantumCritical2003,calabreseEntanglementEntropyQuantum2004}.
For free fermions, the logarithm comes from the Fermi points, where
the momentum occupation jumps from one to zero: each jump
contributes
$\frac{1}{6}\ln\ell$~\cite{jinQuantumSpinChain2004}.
Such logarithmic (critical) entanglement also
arises away from equilibrium. A continuously monitored system follows
stochastic quantum
trajectories~\cite{dalibardWavefunctionApproachDissipative1992,plenioQuantumjumpApproachDissipative1998,daleyQuantumTrajectoriesOpen2014},
whose entanglement can undergo phase
transitions~\cite{liQuantumZenoEffect2018,skinnerMeasurementinducedPhaseTransitions2019,fisherRandomQuantumCircuits2023,caoEntanglementFermionChain2019,albertonEntanglementTransitionMonitored2021}.
Along the trajectory without quantum jumps, the system evolves under a
non-Hermitian Hamiltonian and relaxes to a steady state, the \emph{no-click steady
state}. For free fermions, this state can display area-law, logarithmic, or volume-law entanglement~\cite{turkeshiEntanglementCorrelationSpreading2023,legalVolumetoareaLawEntanglement2023,kawabataEntanglementPhaseTransition2023,granetVolumelawArealawEntanglement2023,zerbaMeasurementPhaseTransitions2023,banerjeeEntanglementTransitionsPeriodically2024}.

The logarithmic phase was recently traced back to \emph{imaginary Dirac
points} (IDPs): momenta at which the decay rates of two bands cross. There, the Bloch state occupied in the
no-click steady state jumps from one eigenvector of the Bloch Hamiltonian to the
other. Because the Hamiltonian is not Hermitian, the two eigenvectors are
not orthogonal, and each IDP contributes $\zeta(r)\ln\ell$ to the entropy,
where $\zeta$ decreases from $1/3$, the value of two Fermi points, to zero
as the overlap $r$ of the two eigenvectors goes from zero to
one~\cite{xiaoAnomalousEntanglementScaling2026}. Like Fermi points, IDPs are
stable against small changes of the parameters. An IDP disappears either
alone, at an exceptional point (EP) where
$r=1$~\cite{bergholtzExceptionalTopologyNonHermitian2021,liUniversalMechanismEntanglement2026},
or by \emph{merging} with a second one, as Dirac points do in
two-dimensional
crystals~\cite{montambauxMergingDiracPoints2009,montambauxUniversalHamiltonianMotion2009,tarruellCreatingMovingMerging2012,bellecTopologicalTransitionDirac2013,rechtsmanTopologicalCreationDestruction2013}.

\begin{figure}[!t]
 \centering
 \includegraphics{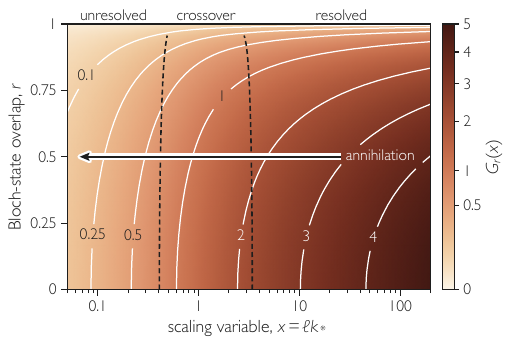}
 \caption{\textbf{Crossover function.} Color: $G_r(x)$, the entanglement
 entropy of a block of $\ell$ cells measured from its value at the merging
 point, Eq.~\eqref{eq:G}, against $x=\ell k_*$ and the overlap $r$ of the
 Bloch states exchanged at each imaginary Dirac point; the two points are
 $2k_*$ apart in momentum. White lines: contours. Dashed lines: where the
 limiting forms for $x\ll1$ (left) and $x\gg1$ (right) deviate from $G_r$ by
 $1\%$. Arrow: at fixed $\ell$ and $r=0.5$, the two points approach each
 other and annihilate.}
 \label{fig:map}
\end{figure}

\begin{figure*}[t]
 \centering
 \includegraphics{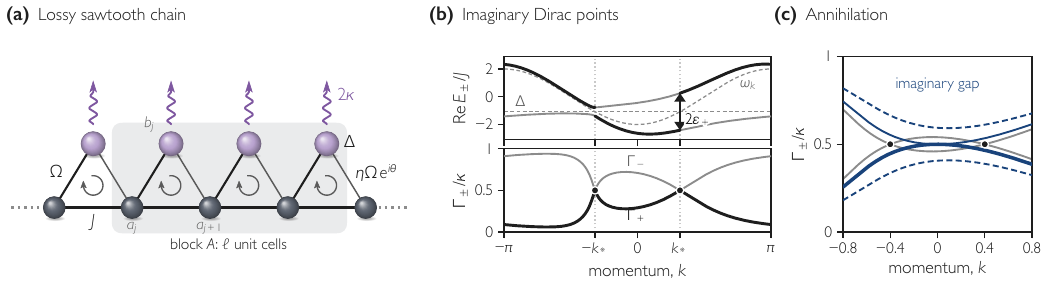}
 \caption{\textbf{Model and annihilation of two imaginary Dirac points.}
 \textbf{(a)}~Chain sites $a_j$ and lossy sites $b_j$ (loss rate $2\kappa$,
 wavy arrows); shaded: a block of $\ell$ unit cells.
 \textbf{(b)}~Real parts of $E_\pm(k)$ and decay rates $\Gamma_\pm(k)$.
 Thick: the mode occupied in the no-click steady state; dashed: $\omega_k$ and
 $\Delta$. The decay rates cross at the IDPs (dots), $k=\pm k_*$, where the
 real parts are split by $2\varepsilon_+$ at $+k_*$ (double arrow) and
 by $2\varepsilon_-$ at $-k_*$. \textbf{(c)}~Decay rates near
 $k=0$ with two IDPs at $k_*=0.4$ (grey), at the merging point $k_*=0$
 (solid), and beyond it, where a gap opens (dashed, $q=0.6$). Parameters:
 $J=\Omega=1$, $\eta=1/2$, $\theta=\pi/2$, $\kappa=\sqrt5/2$ ($r_0=1/2$);
 $k_*=1$ in (b).}
 \label{fig:model}
\end{figure*}

Here, we ask how critical entanglement disappears at such a merging. The
logarithm pre-factor derived in Ref.~\cite{xiaoAnomalousEntanglementScaling2026} requires
blocks much longer than the inverse separation of the IDPs, which diverges
at the merging. For orthogonal states, $r=0$, the merging is a Lifshitz
transition, and the crossover is given by the spectrum of the sine
kernel~\cite{eislerFreefermionEntanglementSpheroidal2013,susstrunkFreeFermionsLine2012,rodneyScalingEntanglementEntropy2013}.
For $r>0$, the correlation matrix of the block is a block Toeplitz matrix
whose symbol jumps between non-orthogonal projectors, whereas the theory of
merging Fisher--Hartwig singularities covers scalar
symbols~\cite{claeysToeplitzDeterminantsMerging2015}.

In this Letter we solve this problem for two IDPs that merge and
annihilate. Our result can be condensed in the following sentence: 
\emph{near the annihilation, the entropy of a block of $\ell$ cells, measured from its value at the
merging point, follows a universal crossover function $G_r(\ell k_*)$ of the block size times the
half-separation $k_*$ of the IDPs, and it depends on the model only through
the overlap $r$ of the Bloch states exchanged at the IDPs} (Fig.~\ref{fig:map}). We obtain $G_r$ exactly for Bloch
states that are piecewise constant in momentum, in terms of the eigenvalues
of the sine kernel, and we show numerically that the entropy of lattice
models approaches it with corrections linear in $k_*$. The coefficient of
$\ln\ell$ thus drops abruptly from $2\zeta(r)$ to zero at the merging point,
and $G_r$ describes how a finite block rounds this step. The crossover can also be probed through particle-number fluctuations~\cite{klichQuantumNoiseEntanglement2009,
songEntanglementEntropyCharge2011,
songBipartiteFluctuationsProbe2012,
calabreseExactRelationsParticle2012}, which are directly accessible from the occupation snapshots used to post-select the no-click state.

\emph{Model.---}We consider spinless fermions on the sawtooth chain of
Fig.~\ref{fig:model}(a). The sites $a_j$ form a tight-binding chain
with hopping $J$. Each site $b_j$ has energy $\Delta$ and is coupled to
$a_j$ and $a_{j+1}$ with amplitudes $\Omega$ and
$\eta\,\Omega\,e^{i\theta}$,
\begin{align*}
 \hat H_0={}&\sum_j\Bigl[-J\,\hat a_j^\dagger\hat a_{j+1}
 +\Omega\,\hat a_j^\dagger\hat b_j
 +\eta\,\Omega\,e^{i\theta}\,\hat a_{j+1}^\dagger\hat b_j+\text{H.c.}\Bigr]
 \\
 &+\Delta\sum_j\hat b_j^\dagger\hat b_j ,
\end{align*}
where the phase $\theta$ sets the magnetic flux through each triangle, and
we set $\hbar=1$. Fermions leave the sites $b_j$ at rate $2\kappa$
(jump operators $\hat L_j=\sqrt{2\kappa}\,\hat b_j$). As long as no particle
is detected leaving the chain, the state evolves under the effective
Hamiltonian
$\hat H_{\mathrm{eff}}=\hat H_0-i\kappa\sum_j\hat b_j^\dagger\hat b_j$~\cite{dalibardWavefunctionApproachDissipative1992,daleyQuantumTrajectoriesOpen2014}.
In momentum space,
$\hat H_{\mathrm{eff}}=\sum_k(\hat a_k^\dagger,\hat b_k^\dagger)\,
\mathcal{H}_k\,(\hat a_k,\hat b_k)^T$ with the Bloch Hamiltonian
\begin{equation}
 \mathcal{H}_k=\begin{pmatrix}\omega_k&t_k\\ t_k^*&\Delta-i\kappa\end{pmatrix},
 \label{eq:bloch}
\end{equation}
where $\omega_k=-2J\cos k$ and
$t_k=\Omega\bigl(1+\eta\,e^{i(\theta-k)}\bigr)$. Its eigenvalues are
$E_\pm(k)=\frac{1}{2}(\omega_k+\Delta-i\kappa)\pm\lambda_k$, with
\begin{equation}
 \lambda_k^2=\Bigl(\frac{\omega_k-\Delta+i\kappa}{2}\Bigr)^2+|t_k|^2
 \label{eq:lambda2}
\end{equation}
and $\operatorname{Im}\lambda_k\ge0$; we call $\bm u_k^{(\pm)}$ the
corresponding normalized right eigenvectors. The two Bloch modes decay at
the rates
$\Gamma_\pm(k)=-\operatorname{Im}E_\pm(k)=\kappa/2\mp\operatorname{Im}\lambda_k$.

For a chain of $L$ cells, starting from a generic initial state at half filling
($N=L$), the normalized state converges at long times
to the no-click steady
state~\cite{diogosoaresSymmetriesConservationLaws2025},
in which the more slowly decaying mode is occupied
at each momentum (End Matter), $\ket{\Psi}=\prod_k\hat d_k^\dagger\ket{0}$, where
$\hat d_k^\dagger=u_k^a\hat a_k^\dagger+u_k^b\hat b_k^\dagger$ and
$\bm u_k\equiv\bm u_k^{(+)}=(u_k^a,u_k^b)^T$, the eigenvector of that mode, is the \emph{occupied Bloch state}.
 Since $\ket{\Psi}$
is a Slater determinant, the entanglement entropy of a block $A$
of $\ell$ consecutive cells of an infinite chain follows from the
eigenvalues $\nu_m$ of its correlation
matrix~\cite{peschelCalculationReducedDensity2003},
\begin{equation}
 (C_A)_{jj'}=\int_{-\pi}^{\pi}\frac{dk}{2\pi}\,e^{ik(j-j')}P(k),
 \qquad S(\ell)=\sum_{m=1}^{2\ell}h(\nu_m) ,
 \label{eq:CA}
\end{equation}
where $j,j'=1,\dots,\ell$, the symbol $P(k)=\bm u_k\bm u_k^\dagger$ is the projector on
the occupied Bloch state, and $h(\nu)=-\nu\ln\nu-(1-\nu)\ln(1-\nu)$.
Where
$\bm u_k$ is smooth, it contributes an area-law term; a jump of $\bm u_k$ gives a
logarithmic contribution~\cite{fisherToeplitzDeterminantsApplications1969,jinQuantumSpinChain2004,aresExactFullCounting2021}.

\emph{Imaginary Dirac points.---}
As momentum varies, the occupied Bloch state $\bm u_k$
follows the more slowly decaying branch until the decay
rates cross, where it jumps to the other branch.
In the sawtooth chain, this happens where the dispersive
band $\omega_k$ crosses the energy of the lossy
sites $\Delta$ [Fig.~\ref{fig:model}(b)],
provided the coupling between the two sublattices is
sufficiently strong, $|t_k|>\kappa/2$.
The two crossing momenta $k=\pm k_*$,
with $\cos k_*=-\Delta/(2J)$, are the
IDPs~\cite{xiaoAnomalousEntanglementScaling2026}.

At each IDP, the two modes have equal decay rates but
their real energies are split by $2\varepsilon_\pm$,
where $\varepsilon_\pm\equiv\lambda_{\pm k_*}
=\sqrt{|t_{\pm k_*}|^2-\kappa^2/4}$.
The size of the jump is controlled by the overlap
of the two Bloch states exchanged there,
\begin{equation}
 r_\pm=\bigl|\bm u_{\pm k_*}^{(+)\dagger}\bm u_{\pm k_*}^{(-)}\bigr|
 =\frac{\kappa}{2\,|t_{\pm k_*}|} ,
 \label{eq:overlap}
\end{equation}
which ranges from $r_\pm=0$ in the absence of loss
to $r_\pm=1$ at $\varepsilon_\pm=0$, where
the two eigenvectors coalesce at an EP of $\mathcal{H}_k$.
Thus the detuning $\Delta$ moves the IDPs, the loss $\kappa$ sets their
overlaps, and the flux makes them inequivalent, $r_+\neq r_-$. The same chain
also lets the two IDPs merge at an EP instead of annihilating, and the flux
sets the kind of this EP~\cite{supp}.

Each IDP contributes a logarithmic term to the
entanglement entropy, with a coefficient fixed by
this overlap. For a block large enough to resolve
the two IDPs, the contributions add up to~\cite{xiaoAnomalousEntanglementScaling2026}
\begin{equation}
 S(\ell)=\bigl[\zeta(r_+)+\zeta(r_-)\bigr]\ln\ell+O(1),
 \qquad \ell k_*\gg1 ,
 \label{eq:XR}
\end{equation}
with
\begin{equation}
 \zeta(r)=\frac{1}{\pi^2}\int_0^1
 \frac{h\bigl(\nu(\gamma;r)\bigr)}{\gamma(1-\gamma)}\,d\gamma ,
 \label{eq:B}
\end{equation}
where $\nu(\gamma;r)\le1/2$ is the smaller root of
$\nu(1-\nu)=T\gamma(1-\gamma)$ and $T\equiv1-r^2$.
We derive this relation below, in Eq.~\eqref{eq:numap}.
The coefficient $\zeta(r)$ decreases from
$1/3$ for orthogonal Bloch states to zero as
the two states coalesce.

\emph{Annihilation.---}
As the energy $\Delta$ of the lossy sites
approaches the band minimum $-2J$ from above, the two
IDPs at $k=\pm k_*$ move toward each other and merge
at $k=0$, with $k_*\simeq[(\Delta+2J)/J]^{1/2}\to0$.
For $\kappa<2|t_0|$ the IDPs merge away from an EP: both overlaps tend to
$r_0=\kappa/(2|t_0|)<1$, so the jumps of $\bm u_k$ stay finite as $k_*\to0^+$ and
disappear only when the IDPs annihilate.

Before the merging, the decay rates cross
linearly at $k=\pm k_*$. At the merging, they touch
quadratically at $k=0$. Lowering $\Delta$ further
takes the lossy level below the band minimum and
opens a gap between the decay rates
[Fig.~\ref{fig:model}(c)].
Near the merging, all three regimes are described by
\begin{equation}
 \Gamma_-(k)-\Gamma_+(k)\simeq
 2\mathcal{D}
 \begin{cases}
 |k^2-k_*^2|, & \Delta>-2J,\\
 k^2,         & \Delta=-2J,\\
 k^2+q^2,     & \Delta<-2J,
 \end{cases}
 \label{eq:universal}
\end{equation}
where $\mathcal{D}=\kappa J/(4\varepsilon_0)$,
$\varepsilon_0=\sqrt{|t_0|^2-\kappa^2/4}$, and
$\Delta=-2J\cosh q$ on the gapped side.
The gap is therefore $2\mathcal{D}q^2$.
Equation~\eqref{eq:universal}
has the same form as the energy splitting
in the universal Hamiltonian of merging Dirac points%
~\cite{montambauxUniversalHamiltonianMotion2009}.

As the IDPs approach each other, the coefficient
of $\ln\ell$ in the limit $\ell\to\infty$ tends to
a finite value,
$\zeta(r_+)+\zeta(r_-)\to2\zeta(r_0)>0$.
At the merging point, the occupied Bloch state becomes
smooth despite the vanishing decay-rate gap.
The entropy thus obeys an area law at and beyond the
merging, and the logarithmic coefficient drops
discontinuously to zero.

\begin{figure*}[t]
 \centering
 \includegraphics{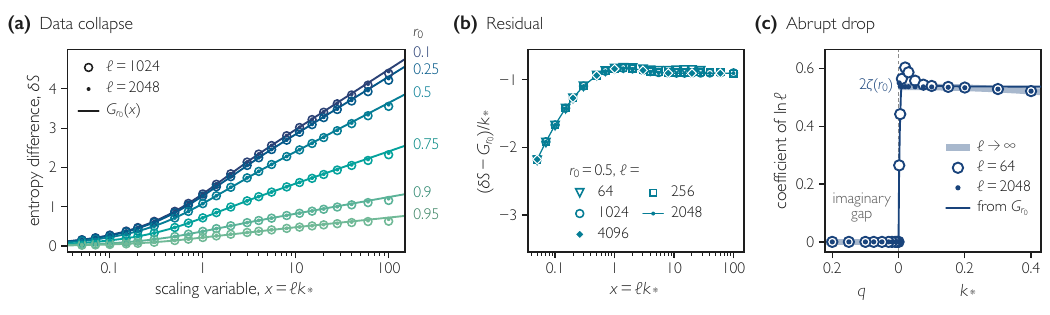}
 \caption{\textbf{Numerical test in the lossy sawtooth chain.}
 \textbf{(a)}~Entropy measured from the merged state, $\delta S$, against
 $x=\ell k_*$ for six overlaps $r_0$ (colors). Lines: $G_{r_0}(x)$,
 Eq.~\eqref{eq:G}, with no free parameter. \textbf{(b)}~Residual divided by
 $k_*$ at $r_0=0.5$: it does not
 depend on $\ell$, so the residual is linear in $k_*$. \textbf{(c)}~Coefficient
 of $\ln\ell$ at $r_0=0.5$ across the merging point, against $k_*$ (two
 IDPs) and $q$ (no IDPs). Thick line: $\ell\to\infty$. Markers: finite-size
 estimates $b_\ell$. Thin line: prediction of Eq.~\eqref{eq:G} for
 $\ell=64$. Parameters: $J=\Omega=1$, $\eta=1/2$, $\theta=\pi/2$,
 $\kappa=\sqrt5\,r_0$, $\Delta=-2J\cos k_*$ or $-2J\cosh q$.}
 \label{fig:collapse}
\end{figure*}

\emph{Crossover function.---}A block of $\ell\lesssim1/k_*$ cells cannot
resolve the two IDPs, so at finite $\ell$ the abrupt drop of the
coefficient of $\ln\ell$ is smoothed. We call \emph{merged state} the no-click steady state at the merging
point, $\Delta=-2J$, where $k_*=0$. Its
entropy $S_{\mathrm{m}}(\ell)$ obeys an area law, and we measure the entropy from it:
$\delta S(\ell,k_*)\equiv S(\ell,k_*)-S_{\mathrm{m}}(\ell)$. We consider the
\emph{scaling limit}, $\ell\to\infty$ and $k_*\to0$ at fixed $x=\ell k_*$.

\begin{figure*}[t]
 \centering
 \includegraphics{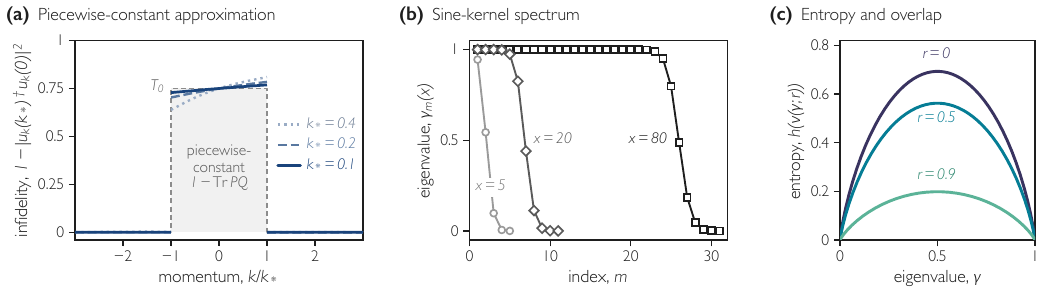}
 \caption{\textbf{From the Bloch states to the crossover function.}
 \textbf{(a)}~Infidelity between the occupied Bloch state with two IDPs at
 $\pm k_*$ and that of the merged state, against $k/k_*$, for $r_0=0.5$
 (parameters of Fig.~\ref{fig:collapse}). Dashed box: piecewise-constant
 approximation, Eq.~\eqref{eq:pc}, in which the infidelity is $T_0=0.75$
 inside the window and zero outside. \textbf{(b)}~Eigenvalues
 $\gamma_m(x)$ of the sine kernel on an interval of length $x$.
 \textbf{(c)}~Entropy $h(\nu(\gamma;r))$ that an eigenvalue $\gamma$
 contributes, twice, to $G_r$.}
 \label{fig:picture}
\end{figure*}

Close to the merging point, $\bm u_k$ differs from the occupied Bloch state
of the merged state only inside the window $|k|<k_*$
[Fig.~\ref{fig:picture}(a)]. As $k_*\to0$, $\bm u_k$ tends inside the window
to the eigenvector $\bm u_0^{(-)}$ of $\mathcal{H}_0$ at the merging point, and outside
to $\bm u_0^{(+)}$, which suggests the symbol
\begin{equation}
 P(k)\;\longrightarrow\;
 \begin{cases}
 Q, & |k|<k_*,\\
 P, & |k|>k_*,
 \end{cases}
 \label{eq:pc}
\end{equation}
where $P=\bm u_0^{(+)}\bm u_0^{(+)\dagger}$
and $Q=\bm u_0^{(-)}\bm u_0^{(-)\dagger}$ are the respective projectors onto
the two limiting Bloch states. Their overlap satisfies
$\operatorname{Tr}(PQ)=r_0^2$.
This \emph{piecewise-constant approximation} keeps the two jumps and
discards the smooth momentum dependence of the Bloch state. The latter is
nearly the same with and without the IDPs, and subtracting $S_{\mathrm{m}}$
removes its contribution. 

The problem can then be solved exactly (details in the End Matter). Inserting Eq.~\eqref{eq:pc} into Eq.~\eqref{eq:CA} gives
\begin{equation}
 C_A=\openone\otimes P+K\otimes(Q-P),
 \quad K_{jj'}=\frac{\sin[k_*(j-j')]}{\pi(j-j')} ,
 \label{eq:CAstep}
\end{equation}
where the first factors act on the cell index and the second ones on
the two sites of a cell, and $K$ is the correlation matrix of a block in a single band filled
up to the Fermi momentum
$k_*$~\cite{peschelCalculationReducedDensity2003,slepianProlateSpheroidalWave1978}.
Let $\bm\phi_m$ be an eigenvector of $K$, with eigenvalue
$0<\gamma_m<1$. For any vector $\bm v$ of a cell,
$C_A(\bm\phi_m\otimes\bm v)=\bm\phi_m\otimes\mathcal{C}(\gamma_m)\bm v$, with
$\mathcal{C}(\gamma)=(1-\gamma)P+\gamma Q$. On the two-dimensional subspace
of the vectors $\bm\phi_m\otimes\bm v$, $C_A$ thus reduces to the $2\times2$
matrix $\mathcal{C}(\gamma_m)$: the density matrix of a mixture of the two
non-orthogonal pure states $\bm u_0^{(+)}$ and $\bm u_0^{(-)}$, with weights
$1-\gamma_m$ and $\gamma_m$. Since $\mathcal{C}(\gamma_m)$ has unit trace,
its eigenvalues are $\nu_m$ and $1-\nu_m$.
From its determinant (End Matter)
\begin{equation}
 \nu_m(1-\nu_m)
 =T_0\,\gamma_m(1-\gamma_m) ,
 \label{eq:numap}
\end{equation}
where $T_0=1-\operatorname{Tr}(PQ)=1-r_0^2$ is the infidelity between the two limiting Bloch states. Since $h(\nu)=h(1-\nu)$, each eigenvalue of $K$ contributes
$2h(\nu(\gamma_m;r_0))$ to the entropy, at every $\ell$ and $k_*$. In the
scaling limit $\gamma_m$ become the eigenvalues $\gamma_m(x)$ of the
sine kernel $\sin(u-u')/[\pi(u-u')]$ on an interval of length
$x$~\cite{slepianProlateSpheroidalWave1961}, and we obtain
\begin{equation}
 \delta S(\ell,k_*)\simeq G_{r_0}(\ell k_*),
 \qquad
 G_r(x)=2\sum_{m}h\bigl(\nu(\gamma_m(x);r)\bigr) .
 \label{eq:G}
\end{equation}
Equation~\eqref{eq:G} is our main result; it has no free parameter. For the
piecewise-constant symbol~\eqref{eq:pc} the convergence to $G_{r_0}(x)$ in the
scaling limit is a theorem, proved in Sec.~S3C of the Supplemental
Material~\cite{supp}. For lattice models Eq.~\eqref{eq:G} is a conjecture,
which we test below.

The two limits of $G_r$ are explicit. For $x\ll1$ the sine kernel has a
single appreciable eigenvalue, $\gamma_1\simeq x/\pi$, so that
\begin{equation}
 G_r(x)\simeq2\,h\bigl(\nu(x/\pi;r)\bigr) ,\qquad x\ll1 ,
 \label{eq:smallx}
\end{equation}
which vanishes as $(2T/\pi)\,x\ln(1/x)$. For $x\gg1$, $G_r(x)\simeq2\,\zeta(r)\ln(2x)+\Upsilon(r)$, which recovers the logarithmic pre-factor~\eqref{eq:XR} of two resolved
IDPs with $r_\pm=r_0$~\cite{xiaoAnomalousEntanglementScaling2026}.
The constant $\Upsilon(r)$, given in the End Matter, fixes the
constant term of the entropy, $S_{\mathrm{m}}+\Upsilon(r_0)+2\zeta(r_0)\ln(2k_*)$,
which diverges logarithmically as the IDPs approach each other. 
 Higher-order corrections in both limits can be
derived using the methods of
Ref.~\cite{mintchevEntanglementEntropiesInterval2022}.

\emph{Physical picture.---}The eigenfunctions of the sine kernel are 
wave packets built from the momenta $|k|<k_*$, of width of order $1/k_*$,
and $\gamma_m$ is the fraction of the $m$th packet inside the
block~\cite{slepianProlateSpheroidalWave1961}. For $x\ll1$ only
$\gamma_1\simeq x/\pi$ is appreciable [Eq.~\eqref{eq:smallx}]. For $x\gg1$, about
$x/\pi$ packets lie inside the block ($\gamma_m\approx1$), of order $\ln x$ are
shared with the complement, and the rest lie outside ($\gamma_m\approx0$)
[Fig.~\ref{fig:picture}(b)]. Only the shared packets contribute to the
entropy. On the $m$th packet the block sees the mixture
$\mathcal{C}(\gamma_m)$, whose entropy requires both a shared packet,
$\gamma_m(1-\gamma_m)>0$, and distinguishable Bloch states,
$T_0=1-r_0^2>0$: Eq.~\eqref{eq:numap} multiplies the two. For $r=0$ each
shared packet contributes $2h(\gamma_m)$, and $G_0(x)$ is
twice the entropy of an interval of length $x$ in a one-dimensional Fermi
gas with unit Fermi
momentum~\cite{eislerFreefermionEntanglementSpheroidal2013,susstrunkFreeFermionsLine2012}:
one band is occupied only inside the window, and the other only outside
it. The merging is then a Lifshitz
transition~\cite{rodneyScalingEntanglementEntropy2013}. For $r>0$ each shared packet contributes less, vanishing at $r=1$
[Fig.~\ref{fig:picture}(c)], while the number of shared packets
is unchanged. Non-Hermiticity enters only through $T_0$.
The map~\eqref{eq:numap} from $\gamma_m$ to $\nu_m$ is the same that
relates the correlation spectra of a free-fermion chain with and without a
conformal defect of transmission probability
$T_0$~\cite{eislerSolutionFermionicEntanglement2010,peschelExactResultsEntanglement2012},
although no defect is present here. This correspondence was noted for the
coefficient $\zeta$ in Ref.~\cite{xiaoAnomalousEntanglementScaling2026};
here it holds for every eigenvalue of the sine kernel, hence for the whole
crossover.

The length $1/k_*$ is the block size needed to resolve the two IDPs: a crossover length, not a correlation length. 
With two IDPs the correlations between two cells at distance $n$ decay
as $1/n$ for every $k_*$; at and beyond the merging point they decay
exponentially, on a finite length~\cite{supp}. What diverges at
the merging point is a time: the inverse of the gap $2\mathcal{D}q^2$, which
sets the time scale to reach the no-click steady state~\cite{supp}. With two IDPs the decay rates cross, and a block of $\ell$ cells relaxes only algebraically, over a time of order $\ell/\mathcal{D}k_*$~\cite{supp}.

\emph{Numerical test.---}We compute the entropy of the
lattice model from Eq.~\eqref{eq:CA} with the exact Bloch states, for six overlaps
between $r_0=0.1$ and $0.95$ and blocks of $64\le\ell\le4096$ cells. After removing the area law entropy at the merging point $S_{\mathrm{m}}$ that is not captured by the piecewise-constant approximation, the
data fall on the curves $G_{r_0}(x)$ with no fitted parameters
[Fig.~\ref{fig:collapse}(a)]. The residual is linear in the separation of
the IDPs: at $r_0=0.5$, $[\delta S-G_{r_0}(x)]/k_*$ is independent of
$\ell$ within $2.3\%$ for $\ell\ge256$ [Fig.~\ref{fig:collapse}(b)]. This is the remaining term the piecewise-constant approximation
discards, namely the smooth momentum dependence of the Bloch states
including the difference between $r_+$ and $r_-$, of order $k_*$. We find
the same collapse, with a residual linear in $k_*$, at eight other
parameter sets of the chain and in five other two-band lattices~\cite{supp}.

The abrupt drop of the coefficient is visible at finite size in the
discrete logarithmic derivative $b_\ell\equiv[S(2\ell)-S(\ell)]/\ln2$,
which tends to the coefficient of $\ln\ell$ as $\ell\to\infty$
[Fig.~\ref{fig:collapse}(c)]. Beyond the merging point the entropy does not
depend on $\ell$ for $\ell\ge64$. With two IDPs, $b_\ell$ follows the
prediction of Eq.~\eqref{eq:G}, $[G_{r_0}(2x)-G_{r_0}(x)]/\ln2$. It rises
from zero around $k_*\approx1/\ell$, overshoots $2\zeta(r_0)$ by up to
$12.5\%$ near $x\approx1$, and approaches it from above. Estimates of the
coefficient taken at $\ell k_*\approx1$ therefore overestimate it.

\emph{Number fluctuations and observability.---}The variance of the number of particles in the block, $\operatorname{Var}N_A=\sum_m\nu_m(1-\nu_m)$, crosses over on the same scale $\ell k_*$ as the entropy. Let $V_{\mathrm{m}}(\ell)$ be
its value in the merged state and
$\delta V\equiv\operatorname{Var}N_A-V_{\mathrm{m}}(\ell)$. In the scaling
limit, Eq.~\eqref{eq:numap} gives
\begin{equation}
 \delta V\simeq\frac{2T_0}{\pi^2}\,W(\ell k_*) ,
 \qquad W(x)=\pi^2\sum_m\gamma_m(x)\bigl[1-\gamma_m(x)\bigr] ,
 \label{eq:variance}
\end{equation}
where $W$ is known in closed form (End Matter): it grows as $\pi x$ for
$x\ll1$ and as $\ln2x+\gamma_{\mathrm{E}}+1$ for $x\gg1$, with $\gamma_{\mathrm{E}}$
the Euler constant. On the lattice, for $0.3\le r_0\le0.95$ and
$\ell=1024$, the data deviate from Eq.~\eqref{eq:variance} by less than
$0.8\%$ of $\delta V$ for $1\le x\le32$~\cite{supp}.

The no-click steady state requires post-selection. The probability of recording no
jump decays as $e^{-\Gamma_{\mathrm{nc}}Lt}$ for a ring of $L$ cells, with
$\Gamma_{\mathrm{nc}}\simeq0.45J$ at $r_0=0.5$~\cite{supp}, so that only small
systems are accessible, as for other entanglement transitions of monitored
systems~\cite{gullansScalableProbesMeasurementinduced2020,noelMeasurementinducedQuantumPhases2022,kohMeasurementinducedEntanglementPhase2023,hokeMeasurementinducedEntanglementTeleportation2023}.
With loss, the no-click record is the same event as finding all $L$
fermions at the end, and these snapshots give $\delta V$ directly, without
measuring the entropy.

\emph{Outlook.---}The annihilation is the generic way in which two IDPs
disappear: it requires tuning one parameter, and it occurs along the whole
line $\Delta=-2J$, $\kappa<2|t_0|$. Approaching the end point of this line, $\kappa=2|t_0|$,
while keeping $\kappa<2|t_{\pm k_*}|$, the two IDPs merge at an EP instead. There
$r_\pm\to1$, the jumps of $\bm u_k$ shrink as the IDPs approach each other,
and the coefficient $\zeta(r_+)+\zeta(r_-)$ vanishes continuously rather
than abruptly~\cite{supp}. The piecewise-constant approximation then has
$P=Q$ and cannot describe the crossover of a finite block, which depends on
the kind of EP, set in our chain by the flux. We leave it to future work.
Two further questions are open. (i)~A proof of Eq.~\eqref{eq:G} for
lattice models, which requires the asymptotics of block Toeplitz
determinants with two merging jumps. (ii)~Models with more than two bands. Our solution carries over when a
single occupied state is exchanged at each IDP, with $r_0$ replaced by the
cosine of the principal angle between the occupied subspaces on its two
sides, as we checked in a three-band chain~\cite{supp}.

\emph{Conclusions.---}We have shown that, when two imaginary Dirac points
annihilate, the critical entanglement of the no-click steady state disappears
abruptly, and that a finite block interpolates between the area law and the
logarithm through a function of $\ell k_*$ fixed by a single number, the
overlap of the two Bloch states exchanged at the IDPs. This overlap has no
counterpart in Hermitian band theory, where it vanishes and our result
reduces to the Lifshitz transition of a Fermi gas. The crossover function
is exact for piecewise-constant Bloch states and agrees with the lattice
numerics in every model we tested, up to corrections linear in the
separation of the IDPs.

\emph{Acknowledgments.---}We thank Federico Balducci for his feedback on the manuscript. F.D.~and F.R.~acknowledge financial support by
the European Union--Next Generation EU with the project ``Quantum Optics in
Many-Body photonic Environments'' (QOMBE) code
SOE2024\_0000084-CUP B77G24000480006.

\emph{Data and code availability.---}The numerical data and archived code supporting this work are available on Zenodo~\cite{salvado-diasDataCode2026}; the code is also available on GitHub~\cite{salvado-diasCode2026}.

\emph{AI use disclosure.---}This work benefited from interactions with Claude Opus~5.5 and Claude Fable~5.2
(Anthropic) and ChatGPT~6.2 Sol (OpenAI). All AI-assisted content was reviewed and
revised by the authors, who take full responsibility for
the final manuscript.

\bibliography{refs_v8}

\clearpage
\onecolumngrid
\section*{End Matter}
\twocolumngrid
\setcounter{secnumdepth}{0}
\raggedbottom
\makeatletter
\def\EMskips{\abovedisplayskip=10pt minus 5pt\belowdisplayskip=10pt minus 5pt
 \abovedisplayshortskip=0pt\belowdisplayshortskip=6pt minus 3pt}
\g@addto@macro\normalsize{\EMskips}
\makeatother
\EMskips
\setlength{\parskip}{0pt}

\subsection*{Exact solution for the piecewise-constant symbol}
Here
we derive Eqs.~\eqref{eq:CAstep}--\eqref{eq:G}. Let $\chi(k)=1$ for
$|k|<k_*$ and $0$ otherwise, so that the symbol~\eqref{eq:pc} is
$P+\chi(k)(Q-P)$. Inserting it into Eq.~\eqref{eq:CA}, and using
$\int_{-\pi}^{\pi}\frac{dk}{2\pi}e^{ik(j-j')}=\delta_{jj'}$,
\begin{equation*}
 \begin{aligned}
 (C_A)_{jj'}
 &=\delta_{jj'}\,P+
 \int_{-k_*}^{k_*}\frac{dk}{2\pi}\,e^{ik(j-j')}\,(Q-P)\\
 &=\delta_{jj'}\,P+
 \frac{\sin[k_*(j-j')]}{\pi(j-j')}\,(Q-P) ,
 \end{aligned}
\end{equation*}
which is Eq.~\eqref{eq:CAstep}, with $K_{jj}=k_*/\pi$. If the IDPs merge at
a momentum $k_0\neq0$, $K_{jj'}$ acquires the phase $e^{ik_0(j-j')}$, which
does not change its spectrum. Let $\gamma_m$ and $\bm\phi_m$,
$m=1,\dots,\ell$, be the eigenvalues and eigenvectors of $K$, with
$0<\gamma_m<1$. In the basis $\bm\phi_m\otimes\bm e_\alpha$, with
$\bm e_\alpha$ the two sites of a cell, $C_A$ is block diagonal, and its
$m$th block is $\mathcal{C}(\gamma_m)=(1-\gamma_m)P+\gamma_mQ$. Its trace is
one, and, using $P^2=P$, $Q^2=Q$ and $\operatorname{Tr}PQ=r_0^2$, its
determinant is
\begin{equation*}
 \begin{aligned}
 \det\mathcal{C}(\gamma)
 &=\frac{1}{2}\Bigl\{\bigl[\operatorname{Tr}\mathcal{C}(\gamma)\bigr]^2
 -\operatorname{Tr}\bigl[\mathcal{C}(\gamma)^2\bigr]\Bigr\}\\
 &=\frac{1}{2}\Bigl\{1-(1-\gamma)^2-\gamma^2-2\gamma(1-\gamma)\,r_0^2\Bigr\}\\
 &=T_0\,\gamma(1-\gamma) .
 \end{aligned}
\end{equation*}
The eigenvalues of $\mathcal{C}(\gamma_m)$ are therefore $\nu_m$ and
$1-\nu_m$ with $\nu_m(1-\nu_m)=T_0\gamma_m(1-\gamma_m)$, which is
Eq.~\eqref{eq:numap}. Since $h(\nu)=h(1-\nu)$, the entropy of the
piecewise-constant symbol is
$S_{\mathrm{pc}}(\ell,k_*)=2\sum_{m=1}^{\ell}h(\nu(\gamma_m;r_0))$ at every
$\ell$ and $k_*$. No approximation has been made beyond Eq.~\eqref{eq:pc}.
With $u=k_*j$, $K$ is the sine kernel sampled with step $k_*$ on an
interval of length $x=\ell k_*$. For $\ell\to\infty$ at fixed $x$ its
eigenvalues converge to the $\gamma_m(x)$, and
$S_{\mathrm{pc}}\to G_{r_0}(x)$ for every $x>0$; the proof is in
Sec.~S3C of Ref.~\cite{supp}. The same block structure gives
$\det(z-C_A)=(-T_0)^{\ell}D_\ell(w)D_\ell(1-w)$, with
$D_\ell(w)=\det(w-K)$ and $w(1-w)=z(1-z)/T_0$: the matrix problem reduces
to two scalar Toeplitz determinants, to which the results on merging
singularities~\cite{claeysToeplitzDeterminantsMerging2015} apply. This is
how we obtain the large-$x$ form of $G_r$.

\subsection*{Limiting forms}
The constant $\Upsilon(r)$ in the
large-$x$ form of $G_r$ is
\begin{equation}
 \Upsilon(r)=-\frac{2}{\pi}\int_{-\infty}^{\infty}db\;
 \operatorname{Re}\psi\Bigl(\frac{1+ib}{2}\Bigr)\,
 h\Bigl(\nu\Bigl(\frac{1}{1+e^{\pi b}};r\Bigr)\Bigr) ,
 \label{eq:app-upsilon}
\end{equation}
with $\psi$ the digamma function. It decreases from $\Upsilon(0)=0.990$,
twice the constant of the Fermi sea~\cite{jinQuantumSpinChain2004}, to
$\Upsilon(0.5)=0.799$ and $\Upsilon(0.95)=0.161$, and it vanishes for
$r\to1$. The function of Eq.~\eqref{eq:variance} is
\begin{equation}
 \begin{aligned}
 W(x)={}&\ln2x+\gamma_{\mathrm{E}}+1-\operatorname{Ci}(2x)\\
 &-\cos2x+\pi x-2x\operatorname{Si}(2x) ,
 \end{aligned}
 \label{eq:W}
\end{equation}
with $\operatorname{Si}$ and $\operatorname{Ci}$ the sine and cosine
integrals; $W(x)/\pi^2$ is the number variance of an interval of length $x$
in a Fermi gas with unit Fermi
momentum~\cite{dysonStatisticalTheoryEnergy1962}.

\subsection*{Occupied state and stability of the IDPs}
The no-click
state at a filling of one fermion per cell keeps the $L$ most slowly
decaying of the $2L$ Bloch modes. Since
$\Gamma_+(k)+\Gamma_-(k)=\kappa$ at every momentum, and
$\Gamma_+(k)\le\Gamma_-(k)$, every mode $+$ decays at least as slowly as
every mode $-$: $\Gamma_+(k)\le\kappa/2\le\Gamma_-(k')$ for all $k$ and
$k'$. The state therefore keeps exactly one mode per momentum, and the
occupied eigenvector changes where the decay rates cross. This holds
whenever $\operatorname{Im}\operatorname{Tr}\mathcal{H}_k$ does not depend on
$k$, for instance for any loss that acts within single unit cells, or for
a Bloch Hamiltonian that is traceless up to a constant. An IDP is a simple
zero of the real, periodic function $\operatorname{Im}\lambda_k^2$ at which
$\operatorname{Re}\lambda_k^2>0$. A small change of the parameters moves
such a zero but cannot remove it. A periodic function changes sign an even
number of times, so an IDP disappears alone only where
$\operatorname{Re}\lambda_k^2$ vanishes at the zero, which is an EP, and
otherwise by merging with a second one.

\clearpage
\onecolumngrid
\def\EMskips{}\normalsize
\setlength{\parskip}{0pt plus 1pt}
\flushbottom
\setcounter{secnumdepth}{2}
\setcounter{section}{0}
\setcounter{equation}{0}
\setcounter{figure}{0}
\setcounter{table}{0}
\renewcommand{\theequation}{S\arabic{equation}}
\renewcommand{\thefigure}{S\arabic{figure}}
\renewcommand{\thetable}{S\arabic{table}}
\renewcommand{\thesection}{S\arabic{section}}
\renewcommand{\theHequation}{S\arabic{equation}}
\renewcommand{\theHfigure}{S\arabic{figure}}
\renewcommand{\theHtable}{S\arabic{table}}
\renewcommand{\theHsection}{S\arabic{section}}

\begin{center}
 {\large\bfseries Supplemental Material for ``Entanglement crossover at the merging of imaginary Dirac points''\par}
 \vspace{1.2ex}
 Francisco Salvado-Dias and Federico Roccati\par
 \vspace{0.4ex}
 {\small\itshape Quantum Theory Group, Dipartimento di Fisica e Chimica -- Emilio Segr\`e,\\ Universit\`a degli Studi di Palermo, I-90123 Palermo, Italy\par}
\end{center}
\begin{list}{}{\leftmargin=55pt\rightmargin=55pt\topsep=0.5ex\parsep=0pt
 \listparindent=1em\itemindent=\listparindent}
\item\relax\small
We give the derivations and the numerical evidence behind the Letter. We
first collect the properties of the lossy sawtooth chain and of its
imaginary Dirac points (IDPs). We then derive the crossover function
$G_r(x)$ and its limiting forms for Bloch states that are piecewise constant
in momentum, and we state which steps are proven and which are conjectured.
We test the data collapse in the sawtooth chain and in five other two-band
lattices, and we extend the result to more than two bands. We show how the coefficient of the logarithm vanishes when the
two IDPs merge at an exceptional point instead of annihilating. Finally, we discuss post-selection, relaxation, number fluctuations, and open chains, and we describe the numerical methods.
\end{list}
\vspace{2ex}
\emph{Outline.} Section~\ref{app:sawtooth} collects the properties of the lossy sawtooth chain: the Bloch states and state selection, the overlap and stability of IDPs, the phase diagram and outcomes of a merging, the local expansion around the merging point, and the parameter paths. Sec.~\ref{app:fh} summarizes why symbol jumps produce a logarithm in the entropy. Section~\ref{app:derivation} derives the crossover function and its limits (hypotheses, exact piecewise-constant solution, scaling limit, small- and large-$x$ forms, unequal overlaps, multi-band extension, and what is proven versus conjectured). Section~\ref{app:models} tests the crossover numerically in the sawtooth chain and in five other two-band lattices. Section~\ref{app:ep} treats two IDPs that merge at an exceptional point (EP). Section~\ref{app:physical} discusses post-selection, relaxation, number variance and correlations, and open chains, and Sec.~\ref{app:numerics} describes the numerical methods.

Equation, figure and table numbers without the prefix S refer to the
Letter; Eqs.~\eqref{eq:app-upsilon} and \eqref{eq:W} are in its End Matter. We use the notation of the
Letter: $k_*$ is the half-separation of the two IDPs, $r_\pm$ their
overlaps, $r_0$ the overlap at the merging point, $T\equiv1-r^2$,
$x=\ell k_*$, and $\delta S\equiv S-S_{\rm m}(\ell)$ is the entropy measured
from the merged state.

\section{Lossy sawtooth chain}
\label{app:sawtooth}

 The lossy sawtooth chain is a two-band model in which two IDPs can be brought together with a tunable overlap and made to either annihilate or merge at an EP. Below we collect its Bloch states and state selection, the overlap and stability of IDPs, their number and merging outcomes in the $(\Delta,\kappa)$ plane, the expansion around the merging point, and the parameter paths used throughout.

\subsection{Bloch states and selection of the occupied one}

We write the Bloch Hamiltonian~\eqref{eq:bloch} as
\begin{equation}
 \mathcal H_k=c_k\,\openone+\mathcal{M}_k,\qquad
 \mathcal{M}_k=\begin{pmatrix}d_k&t_k\\ t_k^*&-d_k\end{pmatrix},\qquad
 c_k=\frac{\omega_k+\Delta-i\kappa}{2},\qquad
 d_k=\frac{\omega_k-\Delta+i\kappa}{2} .
 \label{eq:app-hk}
\end{equation}
The traceless part squares to a multiple of the identity,
$\mathcal{M}_k^2=\lambda_k^2\,\openone$ with
$\lambda_k^2=d_k^2+|t_k|^2=-\det \mathcal{M}_k$, which is Eq.~\eqref{eq:lambda2}.
The eigenvalues of $\mathcal H_k$ are $E_\pm(k)=c_k\pm\lambda_k$, and the
corresponding right eigenvectors are
\begin{equation}
 \bm u_k^{(\pm)}=\frac{1}{\mathcal N_k^{(\pm)}}
 \begin{pmatrix}t_k\\ \pm\lambda_k-d_k\end{pmatrix},
 \qquad \bigl(\mathcal N_k^{(\pm)}\bigr)^2=|t_k|^2+|\lambda_k\mp d_k|^2 .
 \label{eq:app-u}
\end{equation}
Since $\operatorname{Im}c_k=-\kappa/2$ does not depend on $k$, the amplitude
of the mode $\pm$ decays at the rate
$\Gamma_\pm(k)=-\operatorname{Im}E_\pm(k)=\kappa/2\mp\operatorname{Im}\lambda_k$,
and with the convention $\operatorname{Im}\lambda_k\ge0$ the mode $+$ is the
slower one. The decay rate of an eigenmode is $\kappa$ times its weight
on the lossy site, $\Gamma_\pm(k)=\kappa\,|u_k^{b(\pm)}|^2$, with
$u_k^{b(\pm)}$ the second component of $\bm u_k^{(\pm)}$. Indeed, for a
normalized right eigenvector $\bm u$ of $\mathcal H_k$ with eigenvalue $E$,
$E=\bm u^\dagger\mathcal H_k\bm u$, and the only non-Hermitian term of
$\mathcal H_k$ is $-i\kappa$ on the lossy site, so that
$\operatorname{Im}E=-\kappa|u^b|^2$. The more slowly decaying mode thus has
$|u_k^{b(+)}|^2\le1/2$, with equality where the two decay rates are equal,
as at an IDP.

$\hat H_{\rm eff}$ conserves the number of fermions at each momentum,
$\hat n_k=\hat a_k^\dagger\hat a_k+\hat b_k^\dagger\hat b_k$. We consider
initial states with $\hat n_k=1$ for every $k$, for instance the state with
all the sites $a_j$ filled and all the sites $b_j$ empty,
$\prod_k\hat a_k^\dagger\ket0$. At each $k$ the single fermion evolves
as $e^{-i\mathcal H_kt}$ applied to its initial amplitude; decomposing the
latter on $\bm u_k^{(\pm)}$, the component on $\bm u_k^{(-)}$ is
suppressed, relative to the one on $\bm u_k^{(+)}$, by the factor
$e^{-2\operatorname{Im}\lambda_k\,t}$.  After normalization the state converges to the no-click state
$\ket{\Psi}=\prod_k\hat d_k^\dagger\ket{0}$ of the Letter, with
$\bm u_k=\bm u_k^{(+)}$, provided
the initial single-particle state at each $k$ has nonzero overlap with the left eigenvector corresponding to $\bm u_k^{(+)}$. This condition holds for the state above. Indeed, wherever $\operatorname{Im}\lambda_k>0$ the faster-decaying mode $-$ has weight $|u_k^{b(-)}|^2=\Gamma_-(k)/\kappa>1/2$ on the lossy site $b$, so an initial amplitude confined to the lossless site $a$ cannot lie purely along it. The convergence is not uniform in $k$: it
is slow near an IDP, where $\operatorname{Im}\lambda_k\to0$. We come
back to this point in Sec.~\ref{app:physical}.

The same steady state is reached from any initial state with $N=L$
fermions, one per unit cell, that has a nonzero amplitude on it, even if it
does not have a definite $\hat n_k$. The no-click evolution conserves $N$
and selects the $N$ single-particle modes with the smallest decay rates.  Away from the momenta where the two decay rates coincide, all $+$ modes decay more slowly than all $-$ modes, since $\Gamma_+(k)<\kappa/2<\Gamma_-(k')$ for all $k$ and $k'$; the selected $L$ modes are therefore the modes $+$, one per momentum.  Because every quantum jump $\hat L_j=\sqrt{2\kappa}\,\hat b_j$ removes a fermion whereas the no-click evolution conserves $N$, starting with $N=L$ particles and post-selecting on finding all $L$ particles at the end is equivalent to selecting the no-click trajectory.  The half-filling condition $N=L$ is essential. Around each IDP, $\Gamma_+$ is largest and $\Gamma_-$ is smallest: away from half filling ($N\neq L$), a momentum window around each IDP is either left empty ($N<L$) or doubly occupied ($N>L$). Instead of switching between two non-orthogonal states at the IDPs, the projector $P(k)$ then changes rank (between $0$ and $1$, or $1$ and $2$) at the two edges of each window, replacing each IDP with two ordinary Fermi points and giving a logarithmic coefficient of $4\times\frac16=\frac23$ independent of the overlaps.

\subsection{Overlap and stability of imaginary Dirac points}

 At an IDP ($\omega_{\pm k_*}=\Delta$), the occupied Bloch state jumps between the two right eigenvectors $\bm u^{(\pm)}$ of $\mathcal H_{\pm k_*}$. Setting $t=t_{\pm k_*}$, the diagonal entry $d_{\pm k_*}=i\kappa/2$ in Eq.~\eqref{eq:app-hk} is purely imaginary while $\lambda_{\pm k_*}=\varepsilon=\sqrt{|t|^2-\kappa^2/4}$ is real. Substituting these into the eigenvectors~\eqref{eq:app-u} gives $(\mathcal N^{(\pm)})^2=2|t|^2$ and $\bm u^{(+)\dagger}\bm u^{(-)}=\kappa(\kappa-2i\varepsilon)/(4|t|^2)$, whose modulus yields $r=\kappa/(2|t|)$, the overlap formula~\eqref{eq:overlap} of the Letter (equivalently, $T=1-r^2=\varepsilon^2/|t|^2$). For a general $2\times2$ Bloch Hamiltonian, the corresponding expression is given in Eq.~\eqref{eq:rEP}.

\emph{Stability.} As shown in the End Matter of the Letter, IDPs are stable against small perturbations because they sit where the real, smooth, $2\pi$-periodic function $f(k)=\operatorname{Im}\lambda_k^2$ crosses zero with nonzero slope while $\operatorname{Re}\lambda_k^2>0$. In the sawtooth chain, $f(k)=\kappa J(\cos k_*-\cos k)$, whose slope at the crossings, $\pm\kappa J\sin k_*$, is nonzero for $0<k_*<\pi$. Consequently, a small change of the parameters merely shifts each crossing continuously while keeping $\operatorname{Re}\lambda_k^2>0$, so the IDP persists. Because a smooth periodic function changes sign an even number of times, crossings disappear in pairs when two zeros merge into a quadratic touching (at the band edges $k_*\to0$ or $\pi$ in the sawtooth chain), or a single IDP can disappear when $\operatorname{Re}\lambda_k^2$ vanishes at an EP~\cite{liUniversalMechanismEntanglement2026}. The same stability holds for perturbations of $\mathcal H_k$ beyond the sawtooth chain provided $\operatorname{Im}\operatorname{Tr}\mathcal H_k$ does not depend on $k$ (as for any single-cell loss), so that the occupied state still switches at $f(k)=0$; otherwise the no-click state at $N=L$ can fill both modes at some momenta and none at others.

\subsection{Number of imaginary Dirac points and outcomes of a merging}

\begin{figure}[t]
 \centering
 \includegraphics{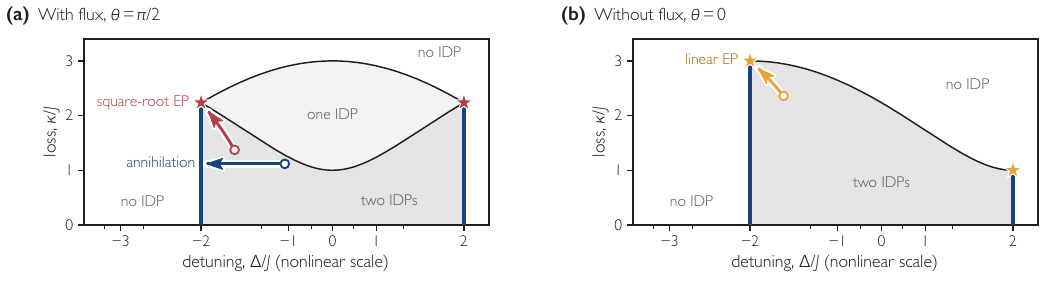}
 \caption{\textbf{Number of imaginary Dirac points.} Regions of the plane
 of the detuning $\Delta$ and the loss $\kappa$ with two, one or no IDPs,
 \textbf{(a)}~with flux, $\theta=\pi/2$, and \textbf{(b)}~without,
 $\theta=0$. Thin black lines: $\kappa=2|t_{\pm k_*}|$, where the IDP at
 $\pm k_*$ disappears at an EP. Thick lines: the band edges
 $\Delta=\pm2J$, where two IDPs annihilate. Stars: the end points of these
 lines, where two IDPs merge at an EP. Arrows: the three paths of
 Table~\ref{tab:paths}, the annihilation path at $r_0=1/2$. The detuning
 axis is linear in $k_*$ for $|\Delta|<2J$ and in
 $\operatorname{arccosh}(|\Delta|/2J)$ outside. Parameters: $J=\Omega=1$,
 $\eta=1/2$.}
 \label{fig:phase}
\end{figure}

 An IDP sits at $+k_*$ if and only if the energy of the lossy sites lies within the band, $|\Delta|<2J$, and the loss stays below the threshold $\kappa<2|t_{k_*}|$; for its partner at $-k_*$, the corresponding loss threshold is $\kappa<2|t_{-k_*}|$ (outside $|\Delta|<2J$, in the gapped region, $\operatorname{Im}\lambda_k^2$ never crosses zero and no IDPs exist). Using the coupling $t_k$ from the Bloch Hamiltonian~\eqref{eq:bloch}, the squared amplitudes at the two crossing momenta are
\begin{equation}
 |t_{\pm k_*}|^2=\Omega^2\bigl[1+\eta^2+2\eta\cos\theta\cos k_*
 \pm2\eta\sin\theta\sin k_*\bigr] .
 \label{eq:app-tpm}
\end{equation}
 When the chain is reciprocal ($\theta=0$ or $\pi$, or $\eta=0$), the two thresholds coincide, and the no-click state has either two IDPs or none [Fig.~\ref{fig:phase}(b)]. When it is nonreciprocal ($\theta\neq0,\pi$ and $\eta\neq0$), they differ, and
between the two lines $\kappa=2|t_{\pm k_*}|$, each of which is a line of
EPs, the state has a single IDP [Fig.~\ref{fig:phase}(a)]. The two
lines join at the band edges $\Delta=\mp2J$ ($k_*=0$ and $k_*=\pi$), at
$\kappa=2|t_0|$ and $\kappa=2|t_\pi|$, respectively. These are the points
where two IDPs merge at an EP. For smaller $\kappa$ the band edges are
lines of annihilation.

\begin{figure*}[t]
 \centering
 \includegraphics{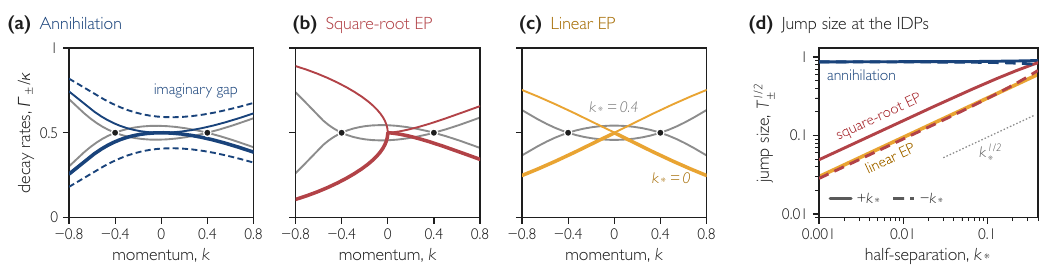}
 \caption{\textbf{Three ways for two imaginary Dirac points to merge.}
 \textbf{(a)--(c)}~Decay rates $\Gamma_\pm(k)$ near $k=0$, in units of
 $\kappa$, with two IDPs at $k_*=0.4$ (thin grey lines; dots: the IDPs) and
 at the merging point (colored lines; thick: the occupied mode).
 \textbf{(a)}~Annihilation: quadratic touching; dashed: beyond the merging
 point, $\Delta=-2J\cosh0.6$. \textbf{(b)}~Square-root EP, with flux.
 \textbf{(c)}~Linear EP, without flux. \textbf{(d)}~Jump size
 $T_\pm^{1/2}$ of the projector on the occupied Bloch state at the IDP at
 $+k_*$ (solid) and at $-k_*$ (dashed; on the linear-EP path $T_+=T_-$, nearly coinciding with the $-k_*$ square-root-EP curve); dotted grey guide: $\propto k_*^{1/2}$. Parameters: $J=\Omega=1$, $\eta=1/2$, on the paths of
 Table~\ref{tab:paths}, with $r_0=1/2$ on the annihilation path.}
 \label{fig:three}
\end{figure*}

 \emph{Outcomes of a merging.} The two IDPs merge at $k_0=0$ when $\Delta\to-2J$ from above, with $k_*=\arccos(-\Delta/2J)\simeq[(\Delta+2J)/J]^{1/2}$. The outcome depends on $\varepsilon_0^2\equiv|t_0|^2-\kappa^2/4$, the value of $\lambda_k^2$ at the merging point ($k=0$, $\Delta=-2J$), and on the flux (Fig.~\ref{fig:three}). For $\varepsilon_0^2>0$ the two IDPs annihilate, as in the Letter: their overlaps tend to $r_0=\kappa/(2|t_0|)<1$, and beyond the merging point an \emph{imaginary gap} opens between the decay rates [Fig.~\ref{fig:three}(a)]. At each IDP, the projector jump $\Delta P_\pm\equiv P(\pm k_*+0^+)-P(\pm k_*-0^+)$ is traceless and Hermitian with $\operatorname{Tr}(\Delta P_\pm^2)=2(1-r_\pm^2)=2T_\pm$, so its eigenvalues are $\pm T_\pm^{1/2}$. Because $r_0<1$, these jumps stay finite up to the annihilation. If instead $\kappa\to2|t_0|$ (so $\varepsilon_0^2\to0$) as $k_*\to0$ along a path on which both IDPs exist, they merge at an EP of $\mathcal H_0$: their overlaps tend to one, and the jumps $T_\pm^{1/2}$ shrink to zero [Fig.~\ref{fig:three}(d)].  In the nonreciprocal chain, the EP is a square-root EP, where the decay rates meet with a square-root cusp [Fig.~\ref{fig:three}(b)] and the occupied Bloch state retains a cusp as well. In the reciprocal chain, the EP is a linear EP, where the decay rates cross linearly [Fig.~\ref{fig:three}(c)] and only a kink remains in the occupied Bloch state. In the $(\Delta,\kappa)$ plane of Fig.~\ref{fig:phase}, annihilation occurs along the band edges, whereas merging at an EP occurs only at their endpoints (stars). More generally, for a nondegenerate merging ($\partial_k^2\operatorname{Im}\lambda_k^2\neq0$ at $k_0$), annihilation requires one condition (two zeros of $\operatorname{Im}\lambda_k^2$ merge), merging at a square-root EP requires a second ($\varepsilon_0^2=0$), and merging at a linear EP requires a third ($A_1\equiv\partial_k\lambda_k^2|_{k_0}=0$, cf.~Eq.~\eqref{eq:app_sawtooth-lamexact}). This third condition is automatically satisfied if a symmetry makes $\lambda_k^2$ even in $k-k_0$. Merging at an EP is analyzed in Sec.~\ref{app:ep}.

\subsection{Expansion around the merging point}

Near the merging point all quantities can be expanded in $k$ and
$k_*$. The results that we use are the condition for two IDPs,
which defines the wedge; the form~\eqref{eq:universal} of the decay rates
near an annihilation, with its validity conditions; and the position
$k_{\rm EP}$ of the nearest EP of $\mathcal H_k$ at complex momentum. We
parametrize the detuning by $k_*$, $\Delta=-2J\cos k_*$. Then
\begin{equation}
 \operatorname{Im}\lambda_k^2=\kappa J(\cos k_*-\cos k)
 \simeq\frac{\kappa J}{2}\,(k^2-k_*^2) ,
 \label{eq:app-imlam}
\end{equation}
while the real part at the two IDPs follows from Eq.~\eqref{eq:app-tpm},
\begin{equation}
 \varepsilon_\pm^2=\varepsilon_0^2\pm A_1\sin k_*
 -2\eta\,\Omega^2\cos\theta\,(1-\cos k_*),
 \qquad
 \varepsilon_0^2=|t_0|^2-\frac{\kappa^2}{4},
 \qquad
 A_1=2\eta\,\Omega^2\sin\theta .
 \label{eq:app-wedge}
\end{equation}
Here $A_1=\partial_k|t_k|^2$ at $k=0$ is the coefficient of the term
linear in $k$ in the expansion of $\lambda_k^2$ at the merging point,
\begin{eqnarray}
 \lambda_k^2&=&\varepsilon_0^2+A_1\sin k
 +\bigl(i\kappa J-2\eta\Omega^2\cos\theta\bigr)(1-\cos k)
 +J^2(1-\cos k)^2\nonumber\\
 &=&\varepsilon_0^2+A_1k+A_2k^2+O(k^3),
 \qquad A_2=-\eta\Omega^2\cos\theta+\frac{i\kappa J}{2} ,
 \label{eq:app_sawtooth-lamexact}
\end{eqnarray}
and it is the quantity that distinguishes the two kinds of EP
(Sec.~\ref{app:ep}).  It vanishes when the chain is reciprocal.

\emph{Wedge.} Both IDPs exist only if
$\varepsilon_0^2-2\eta\Omega^2\cos\theta\,(1-\cos k_*)>|A_1|\sin k_*$, that
is, for $\varepsilon_0^2>|A_1|k_*+O(k_*^2)$.  For a nonreciprocal chain ($A_1\neq0$), a merging at an EP with two IDPs can therefore be approached only from inside a wedge of
the plane $(k_*,\varepsilon_0^2)$. On a linear $\Delta$ axis the wedge would be a thin
region along the band edge, because $\Delta+2J\simeq Jk_*^2$;
Fig.~\ref{fig:phase}(a) uses an abscissa linear in $k_*$, on which the
wedge is the two-IDP region between the band edge and the line
$\kappa=2|t_{-k_*}|$ that ends at the star at $\Delta=-2J$.

\emph{Decay rates near an annihilation.} For $\varepsilon_0^2>0$ the
decay rates of the two modes differ by
\begin{equation}
 \Gamma_-(k)-\Gamma_+(k)=2\operatorname{Im}\lambda_k
 \simeq\frac{\kappa J}{2\varepsilon_0}\,\bigl|k^2-k_*^2\bigr| ,
 \label{eq:app-universal}
\end{equation}
which is Eq.~\eqref{eq:universal} with
$\mathcal D=\kappa J/(4\varepsilon_0)$. It holds for $k,k_*\ll1$ and
$|\lambda_k^2-\varepsilon_0^2|\ll\varepsilon_0^2$, which requires in
particular  $|A_1k|\ll\varepsilon_0^2$, $|A_2|k^2\ll\varepsilon_0^2$, and $\kappa J|k^2-k_*^2|\ll\varepsilon_0^2$. These conditions become more
restrictive as $\varepsilon_0\to0$; on the annihilation path, where
$\varepsilon_0^2=|t_0|^2T_0$, the window of validity closes as $r_0\to1$.
 At $r_0=0.5$ and $k_*=0.1$, Eq.~\eqref{eq:app-universal} is already $15.7\%$ above the exact value at $k=0.3$ and $16.4\%$ below it at $k=-0.3$. Two
linear crossings merge into a quadratic touching and then, for
$\Delta<-2J$, where $k_*^2\to-q^2$ with $\Delta=-2J\cosh q$, open the
imaginary gap $\kappa Jq^2/(2\varepsilon_0)=2\mathcal Dq^2$, under the same
conditions with $k_*^2$ replaced by $-q^2$. This is the one-dimensional cut
of the universal Hamiltonian of merging Dirac
points~\cite{montambauxMergingDiracPoints2009,montambauxUniversalHamiltonianMotion2009},
with decay rates in place of energies.

\emph{Nearest exceptional point.} Away from the IDPs, the Bloch state
varies with $k$ on the scale set by the nearest EP of $\mathcal H_k$ at
complex momentum, the zero $k_{\rm EP}$ of $\lambda_k^2$ closest to
$k_0=0$. At the merging point, for $A_1\neq0$ and small $\varepsilon_0^2$,
\begin{equation}
 k_{\rm EP}=-\frac{\varepsilon_0^2}{A_1}-\frac{A_2\,\varepsilon_0^4}{A_1^3}
 +O(\varepsilon_0^6) .
 \label{eq:kEP}
\end{equation}
The expansion is in powers of $|A_2|\varepsilon_0^2/A_1^2$. On the
annihilation path the leading term gives $|k_{\rm EP}|\simeq|t_0|^2T_0/A_1$,
which is only the asymptote for $r_0\to1$: at $r_0=0.5$ it gives $0.9375$,
whereas the exact value is $|k_{\rm EP}|=0.7652$.  For a reciprocal chain ($A_1=0$), the expansion fails, and $|k_{\rm EP}|\simeq\varepsilon_0/|A_2|^{1/2}$ instead.
 We expect the piecewise-constant approximation~\eqref{eq:pc} to hold when $k_*\ll|k_{\rm EP}-k_0|$.

\subsection{The three paths}

Unless stated otherwise, the data are obtained for $J=\Omega=1$ and
$\eta=1/2$, along three paths parametrized by $k_*$, with
$\Delta=-2J\cos k_*$ in all cases (Table~\ref{tab:paths} and arrows in
Fig.~\ref{fig:phase}). The annihilation path is the one of the Letter; the
two EP paths are used in Sec.~\ref{app:ep}.

\begin{table}[h]
\caption{The three paths, parametrized by the
half-separation $k_*$ of the two IDPs, with $J=\Omega=1$, $\eta=1/2$ and
$\Delta=-2J\cos k_*$: flux $\theta$, loss $\kappa$,  the value $\varepsilon_0^2=|t_0|^2-\kappa^2/4$ at the merging point, and the
splittings $\varepsilon_\pm^2$ and $T_\pm=1-r_\pm^2=\varepsilon_\pm^2/|t_{\pm k_*}|^2$
at the two IDPs. At $k_*=0$, $\kappa=2|t_0|$ equals $\sqrt5$ on the
square-root-EP path and $3$ on the linear-EP path.}
\label{tab:paths}
\begin{ruledtabular}
\begin{tabular}{lccccc}
path & $\theta$ & $\kappa$ & $\varepsilon_0^2$ & $\varepsilon_\pm^2$ & $T_\pm$\\
\hline
annihilation & $\pi/2$ & $\sqrt5\,r_0$ & $\frac54T_0$ &
$\frac54T_0\pm\sin k_*$ &
$\bigl(\frac54T_0\pm\sin k_*\bigr)/\bigl(\frac54\pm\sin k_*\bigr)$\\
square-root EP & $\pi/2$ & $2\bigl(\frac54-2\sin k_*\bigr)^{1/2}$ &
$2\sin k_*$ & $(2\pm1)\sin k_*$ &
$(2\pm1)\sin k_*/\bigl(\frac54\pm\sin k_*\bigr)$\\
linear EP & $0$ & $2\bigl(\frac54+\cos k_*-2\sin k_*\bigr)^{1/2}$ &
$2\sin k_*+1-\cos k_*$ & $2\sin k_*$ &
$2\sin k_*/\bigl(\frac54+\cos k_*\bigr)$\\
\end{tabular}
\end{ruledtabular}
\end{table}

\emph{Annihilation path:} $\theta=\pi/2$ and $\kappa=2r_0|t_0|$
fixed, with $|t_0|^2=\Omega^2(1+\eta^2)=5/4$. Then
$\varepsilon_0^2=|t_0|^2T_0$, with $T_0=1-r_0^2$, and the two overlaps
are
\begin{equation}
 r_\pm=r_0\,\frac{|t_0|}{|t_{\pm k_*}|}
 =r_0\Bigl[1\mp\frac{A_1}{2|t_0|^2}\,k_*+O(k_*^2)\Bigr] :
\end{equation}
they differ at first order in $k_*$, while their mean stays at $r_0$ up to
$O(k_*^2)$. Two IDPs exist for $\sin k_*<|t_0|^2T_0/A_1$, that is, for
$\sin k_*<0.9375$ at $r_0=1/2$.

\emph{EP paths:} we choose both EP paths in Table~\ref{tab:paths} so that $T_\pm=1-r_\pm^2$ vanish linearly with $k_*$, allowing a direct comparison. On the square-root-EP path ($\theta=\pi/2$), staying inside the two-IDP wedge $\varepsilon_0^2>A_1\sin k_*$ of Eq.~\eqref{eq:app-wedge} requires $\varepsilon_0^2$ to vanish no faster than $k_*$, so we set $\varepsilon_0^2=2A_1\sin k_*$, twice the wedge threshold. On the linear-EP path ($\theta=0$), there is no wedge ($A_1=0$), and we set $\kappa^2/4=|t_{k_*}|^2-2\Omega^2\sin k_*$ so that $\varepsilon_+^2=\varepsilon_-^2=2\Omega^2\sin k_*$ vanishes at the same linear rate. Paths on which $T_\pm$ vanishes as $k_*^2$ are discussed in Sec.~\ref{app:ep}.

\section{Toeplitz matrices and Fisher--Hartwig asymptotics}
\label{app:fh}

This section recalls why, for the projector symbols considered here, jumps of the correlation-matrix symbol make the entanglement entropy grow as $\ln\ell$, while smooth parts give an area law (for reviews see Refs.~\cite{peschelReducedDensityMatrices2009,deiftToeplitzMatricesToeplitz2013}).
A \emph{Toeplitz matrix} has entries $C_{jj'}=c_{j-j'}$ ($j,j'=1,\dots,\ell$) given by the Fourier coefficients $c_n=\int_{-\pi}^{\pi}\frac{dk}{2\pi}\,e^{ikn}f(k)$ of a function $f(k)$ on the circle, called the \emph{symbol}.
When $f(k)$ is a $p\times p$ matrix, $C$ is block Toeplitz: the correlation matrix $C_A$ of a block of $\ell$ unit cells in the no-click state has this form, with the $2\times2$ occupied-state projector $P(k)$ of Eq.~\eqref{eq:CA} as its symbol.
Because the eigenvalues $\nu_m$ of $C_A$ lie in $[0,1]$, the entropy of Eq.~\eqref{eq:CA} can be written as a contour integral~\cite{jinQuantumSpinChain2004},
\begin{equation}
 S(\ell)=\frac{1}{2\pi i}\oint d\lambda\,h(\lambda)\,
 \frac{d}{d\lambda}\ln\det(\lambda-C_A) ,
 \label{eq:app_fh-contour}
\end{equation}
along a contour encircling $[0,1]$ and pinched at its endpoints $0$ and $1$, where $h$ vanishes (understood as the limit of a contour encircling $[-\epsilon,1+\epsilon]$ as $\epsilon\to0^+$, so exact eigenvalues at $0$ and $1$ contribute zero).
One obtains the large-$\ell$ entropy by inserting the asymptotics of the Toeplitz determinant $\det(\lambda-C_A)$, whose symbol is $\lambda-f(k)$, into Eq.~\eqref{eq:app_fh-contour}, assuming that the limit $\ell\to\infty$ can be exchanged with the pinched contour integral.

For a smooth symbol, the strong Szeg\H{o} theorem and its matrix generalization due to Widom~\cite{widomAsymptoticBehaviorBlock1974,widomAsymptoticBehaviorBlock1976} give $\ln\det(\lambda-C_A)=\ell E_1(\lambda)+E_0(\lambda)+o(1)$, with $E_1(\lambda)=\int_{-\pi}^{\pi}\frac{dk}{2\pi}\ln\det[\lambda-f(k)]$.
For any rank-$q$ projector symbol, $\det[\lambda-f(k)]=\lambda^{p-q}(\lambda-1)^q$ does not depend on $k$, so the derivative of the $\ell$-linear term has poles only at $\lambda=0$ and $1$, where $h(\lambda)$ vanishes.
The entropy therefore approaches a constant (for the XY spin chain, an exactly solvable model with a $2\times2$ matrix symbol, this constant was obtained in Ref.~\cite{itsEntropyXYSpin2006}).

By contrast, a jump in a scalar symbol contributes an oscillatory $1/n$ term to the correlation-matrix entries $c_n$.
In Fisher--Hartwig asymptotics~\cite{fisherToeplitzDeterminantsApplications1969,deiftAsymptoticsToeplitzHankel2011}, a fixed-position jump across which the symbol changes by a factor $e^{\pm2\pi i\beta}$ ($|\operatorname{Re}\beta|<1/2$) contributes $-\beta^2\ln\ell$ to the logarithm of the determinant.
Across a Fermi point where $f(k)$ jumps between $0$ and $1$, $\lambda-f(k)$ changes by $(\lambda-1)/\lambda$ (or its inverse), contributing $-\beta(\lambda)^2\ln\ell$ to $\ln\det(\lambda-C_A)$ with
\begin{equation}
 \beta(\lambda)=\frac{1}{2\pi i}\ln\frac{\lambda-1}{\lambda}
 \label{eq:app_fh-beta}
\end{equation}
on the principal branch, which yields $\frac16\ln\ell$ per Fermi point upon insertion into Eq.~\eqref{eq:app_fh-contour}~\cite{jinQuantumSpinChain2004}.
For a matrix symbol, the scalar jump factor is replaced by the jump matrix $(\lambda-P)^{-1}(\lambda-Q)$ built from the projectors $P$ and $Q$ on the two sides of the jump.
At an IDP between two non-orthogonal states with overlap $r$, $(Q-P)^2=T\,\openone_2$ on the two-dimensional exchanged subspace (with $T=1-r^2$), so the jump matrix has determinant one and eigenvalues $e^{\pm2\pi i\beta(w)}$ with $w(1-w)=\lambda(1-\lambda)/T$: the IDP acts like two scalar jumps with opposite exponents evaluated at $w$ and contributes $\zeta(r)\ln\ell$, Eq.~\eqref{eq:B} ($\frac13\ln\ell$ at $r=0$)~\cite{xiaoAnomalousEntanglementScaling2026}.
Fixed-position block Toeplitz asymptotics are treated in Ref.~\cite{basorAsymptoticsBlockToeplitz2025}.

Standard Fisher--Hartwig asymptotics assumes fixed jump positions: for two scalar jumps at $\pm k_*$ with opposite exponents $\pm\beta$, the expansion carries $-2\beta^2\ln(2\ell\sin k_*)$, requiring $\ell k_*\gg1$ and breaking down as the jumps merge ($k_*\to0$).
For scalar symbols, Claeys and Krasovsky~\cite{claeysToeplitzDeterminantsMerging2015} obtained asymptotics uniform in the jump separation in terms of a Painlev\'e~V transcendent (see also Ref.~\cite{claeysEmergenceSingularityToeplitz2011}), matching the Fredholm determinant of the sine kernel on $[0,x]$~\cite{jimboDensityMatrixImpenetrable1980} in the scaling limit $\ell\to\infty$ at fixed $x=\ell k_*$.
To our knowledge, no analogous uniform result is available for matrix symbols whose jumps connect non-orthogonal states, which is why the crossover formula~\eqref{eq:G} remains a conjecture for lattice models.

\section{Derivation of the crossover function}
\label{app:derivation}

 Here we derive the crossover function $G_r(x)$ and its small- and large-$x$ limits, obtaining Eqs.~\eqref{eq:CAstep}--\eqref{eq:smallx} and the large-$x$ form quoted in the Letter. We also extend the analysis to unequal overlaps and to models with more than two bands, and close with a summary of what is proven and what is not. The two-band numerical collapse tests are collected in Sec.~\ref{app:models}.

\subsection{Hypotheses}
\label{app:assumptions}

\begin{enumerate}
\item[(H1)] \emph{Two bands, one occupied.} The symbol is a rank-one
projector, $P(k)=\bm u_k\bm u_k^\dagger$, with $\bm u_k$ the normalized
right eigenvector of a $2\times2$ Bloch Hamiltonian $\mathcal H_k$ selected by
$\operatorname{Im}\lambda_k\ge0$ (Sec.~\ref{app:sawtooth}).
Section~\ref{app:multiband} relaxes this hypothesis.
\item[(H2)] \emph{Two IDPs that annihilate.}  For small enough $k_*>0$, the symbol is analytic on the real axis except for two jumps at $k_0\pm k_*$.
At the merging point, $k_*=0$, the two eigenvalues of
$\mathcal H_{k_0}$ are distinct, $\lambda_{k_0}^2=\varepsilon_0^2>0$, so
that $\mathcal H_{k_0}$ is not at an EP and its two right eigenvectors
$\bm u_{k_0}^{(\pm)}$ have overlap $r_0=|\bm u_{k_0}^{(+)\dagger}\bm u_{k_0}^{(-)}|<1$;
$\bm u_{k_0}^{(+)}$ is the one occupied in the merged state. The merged symbol is analytic on
the real axis, and the merged state obeys an area law. $P$ and $Q$ denote
the projectors on $\bm u_{k_0}^{(+)}$ and $\bm u_{k_0}^{(-)}$, respectively;
they are defined at the merging point.
\item[(H3)] \emph{Path.} The Bloch Hamiltonian depends on $k_*$ as
$\mathcal H_k(k_*)=\mathcal H_k(0)+O(k_*^2)$. This holds on the
annihilation path, where $k_*$ enters only through $\Delta=-2J\cos k_*$.
{ For $r_0>0$, it implies that the two overlaps $r_\pm=r_0\pm\rho_1k_*+O(k_*^2)$ can differ at first order, while their mean stays at $r_0$ up to $O(k_*^2)$ [Sec.~\ref{app:unequal}].}
\item[(H4)] \emph{Piecewise-constant approximation.} In the scaling limit
$\ell\to\infty$, $k_*\to0$ at fixed $x=\ell k_*$, the entropy of the block,
measured from that of the merged state, equals the entropy of the
piecewise-constant symbol
\begin{equation}
 P_{\rm pc}(k)=P+\chi_{k_*}(k-k_0)\,(Q-P) ,
 \label{eq:app-pc}
\end{equation}
where $\chi_{k_*}(p)=1$ for $|p|<k_*$ and $0$ otherwise.
\end{enumerate}
(H1)--(H3) are properties of the model and of the path, which we have
checked for the annihilation path of the sawtooth chain. (H4) is not
{proven; its status is discussed in Sec.~\ref{app:status}. Its natural validity condition is $k_*\ll|k_{\rm EP}-k_0|$: because the nearest complex-momentum EP $k_{\rm EP}$ of $\mathcal H_k$ [Eq.~\eqref{eq:kEP}] is a branch point of the Bloch eigenvector $\bm u_k$, its distance from $k_0$ in the complex-$k$ plane sets the momentum scale over which $\bm u_k$ varies smoothly, so this validity window narrows as $r_0\to1$.}

\subsection{Exact solution of the piecewise-constant problem}

With the piecewise-constant symbol the correlation matrix takes the
form~\eqref{eq:CAstep} at every $\ell$, as shown in the End Matter of the
Letter; if the IDPs merge at $k_0\neq0$, $K$ acquires the phase
$e^{ik_0(j-j')}$, which a unitary transformation inside the block removes.
Each eigenvalue $\gamma_m$ of $K$ gives a pair of eigenvalues $\nu_m$,
$1-\nu_m$ of $C_A$, related to it by Eq.~\eqref{eq:numap}, so that the
entropy of the piecewise-constant symbol is, for every $\ell$ and every
$k_*$,
\begin{equation}
 S_{\rm pc}(\ell,k_*)=2\sum_{m=1}^{\ell}h\bigl(\nu(\gamma_m;r_0)\bigr) .
 \label{eq:app-Spc}
\end{equation}
{Because each $2\times2$ block $\mathcal C(\gamma_m)$ has eigenvalues $\nu_m$ and $1-\nu_m$ satisfying $\nu_m(1-\nu_m)=T_0\gamma_m(1-\gamma_m)$, the block structure gives two exact identities. Since every $2\times2$ block obeys $\mathcal C(\gamma_m)[\openone_2-\mathcal C(\gamma_m)]=T_0\gamma_m(1-\gamma_m)\openone_2$, the full correlation matrix satisfies}
\begin{equation}
 C_A(\openone-C_A)=T_0\,K(\openone-K)\otimes\openone_2 .
 \label{eq:app-matrixid}
\end{equation}
 The block characteristic polynomial $z^2-z+T_0\gamma_m(1-\gamma_m)=-T_0(w-\gamma_m)(1-w-\gamma_m)$ also factorizes the determinant into scalar determinants,
\begin{equation}
 \det(z-C_A)=(-T_0)^{\ell}\,D_\ell(w)\,D_\ell(1-w),\qquad
 D_\ell(w)=\det(w-K),\qquad w(1-w)=\frac{z(1-z)}{T_0} ,
 \label{eq:app-detfact}
\end{equation}
where $D_\ell(w)$ is a Toeplitz determinant with a scalar symbol equal to
$w-1$ inside the window and to $w$ outside. Once the piecewise-constant
approximation is made, the matrix problem thus reduces to two copies of a
scalar one. 

\emph{Defect map.} Equation~\eqref{eq:numap} has the same form as the
relation $\nu'(1-\nu')=T\nu(1-\nu)$ between the eigenvalues $\nu'$ and
$\nu$ of the correlation matrix of one half of a free-fermion chain with
and without a conformal defect of transmission probability $T$ at the cut
[Ref.~\cite{peschelExactResultsEntanglement2012}, Eq.~(8)], and
Eq.~\eqref{eq:app-matrixid} has the form of the same relation written for
overlap matrices [Ref.~\cite{peschelExactResultsEntanglement2012},
Eq.~(9)], with $T=T_0$.
{The same algebraic map relates the correlation eigenvalues in both problems. The undeformed spectra correspond to different geometries, a half-chain cut at the defect there and a finite block with a momentum window $[-k_*,k_*]$ here.}

\subsection{Scaling limit at fixed $x$}
\label{app:scaling}

In the scaling limit, $\ell\to\infty$ at fixed $x=\ell k_*$, the
eigenvalues of $K$ converge to those of the integral operator $K_x$ with the sine kernel on an interval of length $x$,
\begin{equation}
 \int_0^x\frac{\sin(u-u')}{\pi(u-u')}\,\phi_m(u')\,du'
 =\gamma_m(x)\,\phi_m(u) ,
 \label{eq:app-sine}
\end{equation}
whose eigenfunctions are the prolate spheroidal wave functions with
bandwidth parameter $x/2$~\cite{slepianProlateSpheroidalWave1961}, and
\begin{equation}
 \lim_{\ell\to\infty}S_{\rm pc}(\ell,x/\ell)=G_{r_0}(x)
 \qquad\text{for every }x>0 ,
 \label{eq:app-limit}
\end{equation}
which is Eq.~\eqref{eq:G} for the piecewise-constant symbol. 
The proof has two steps. First, partitioning $[0,x]$ into $\ell$ subintervals of width $k_*=x/\ell$ lifts $K$ to a piecewise-constant integral operator on $L^2([0,x])$ with the same nonzero spectrum, whose kernel evaluates the sine kernel on the grid $u=k_*j$. Because the sine kernel is smooth, this operator differs from $K_x$ of Eq.~\eqref{eq:app-sine} by $O(x^2/\ell)$ in Hilbert--Schmidt norm, so each eigenvalue $\gamma_m$ of $K$ converges to $\gamma_m(x)$ at rate $O(1/\ell)$.

Second, we bound the tail of the sum~\eqref{eq:app-Spc} uniformly in $\ell$. Truncating the Taylor series of $\sin(u-u')/[\pi(u-u')]$ at order $2M$ leaves a polynomial kernel of degree $2M$ (hence of rank at most $2M+1$) plus a remainder uniformly bounded on $[0,x]^2$ by $x^{2M+2}/[\pi(2M+3)!]$. Since the operator norm on $[0,x]$ is at most $x$ times the pointwise bound, the min-max principle gives
\begin{equation}
 \gamma_{2M+2}\le\frac{x}{\pi}\,\frac{x^{2M+2}}{(2M+3)!}
 \label{eq:app-tailbound}
\end{equation}
for every $\ell$ (and $\gamma_{2M+3}\le\gamma_{2M+2}$ by eigenvalue monotonicity). Because $h(\nu(\gamma;r))=O(\gamma\ln\gamma)$ at small $\gamma$, Eq.~\eqref{eq:app-tailbound} dominates the sum~\eqref{eq:app-Spc} by a convergent series independent of $\ell$, so the $\ell\to\infty$ limit can be taken term by term. Since $h(\nu)$ is not Lipschitz at $\nu=0$, the $O(1/\ell)$ eigenvalue convergence bounds $|S_{\rm pc}(\ell,x/\ell)-G_{r_0}(x)|$ only as $1/\ell$ up to logarithmic factors, whereas numerically it decreases as $\ell^{-2}$. Together with (H4), Eq.~\eqref{eq:app-limit} gives Eq.~\eqref{eq:G} for the lattice.

Two spectral sums of $K_x$ are used in the Letter, fixing the small-$x$ one-mode form~\eqref{eq:smallx} and the particle-number variance~\eqref{eq:variance}, respectively:
\begin{equation}
 \sum_m\gamma_m(x)=\frac{x}{\pi},\qquad
 \sum_m\gamma_m(x)\bigl[1-\gamma_m(x)\bigr]=\frac{W(x)}{\pi^2} ,
 \label{eq:app-traces}
\end{equation}
with $W(x)$ given in Eq.~\eqref{eq:W}.
The first identity is $\operatorname{Tr}K_x=\int_0^x du\,(1/\pi)$.
For the second, because the sine kernel on $\mathbb R$ is a projector, $\int_{-\infty}^{\infty}du'\,\sin^2(u-u')/[\pi^2(u-u')^2]=1/\pi$: subtracting $\operatorname{Tr}(K_x^2)$ leaves the elementary integral $\operatorname{Tr}(K_x-K_x^2)=\int_0^xdu\int_{\mathbb R\setminus[0,x]}du'\,\sin^2(u-u')/[\pi^2(u-u')^2]$, which is the number variance of a block in a one-dimensional Fermi gas~\cite{dysonStatisticalTheoryEnergy1962,dysonStatisticalTheoryEnergy1963,costinGaussianFluctuationRandom1995}.

\subsection{Limiting forms of $G_r(x)$ and derivation of $\Upsilon(r)$}
\label{app:limits}

\emph{Unresolved IDPs ($x\ll1$).} For $x\ll1$ the sine kernel has a single appreciable eigenvalue, $\gamma_1\simeq x/\pi$, giving the one-mode form $G_r(x)\simeq2h(\nu(x/\pi;r))$, Eq.~\eqref{eq:smallx} of the Letter. As shown by the left dashed line in Fig.~\ref{fig:map} of the Letter, the one-mode form stays within $1\%$ of $G_r(x)$ up to $x=0.408$, $0.418$, and $0.464$ at $r=0$, $0.5$, and $0.9$, respectively.

\emph{Resolved IDPs ($x\gg1$).} For $x\gg1$,
\begin{equation}
 G_r(x)\simeq2\,\zeta(r)\ln(2x)+\Upsilon(r) ,
 \label{eq:largex}
\end{equation}
the large-$x$ form quoted in the Letter, which stays within $1\%$ of $G_r(x)$ from $x=3.408$, $3.333$, and $3.018$ onward at $r=0$, $0.5$, and $0.9$, respectively (right dashed line in Fig.~\ref{fig:map} of the Letter). The logarithmic coefficient matches Ref.~\cite{xiaoAnomalousEntanglementScaling2026}, while the additive constant $\Upsilon(r)$ is given by the one-dimensional integral~\eqref{eq:app-upsilon} and listed in Table~\ref{tab:upsilon}. We derive Eqs.~\eqref{eq:largex} and~\eqref{eq:app-upsilon} below from the asymptotics of Toeplitz determinants with two merging jumps~\cite{claeysToeplitzDeterminantsMerging2015}.

\begin{table}[b]
\caption{The constant $\Upsilon(r)$ of Eq.~\eqref{eq:app-upsilon} and
the coefficient $2\zeta(r)$ of the logarithm, for the overlaps used in this
work.}
\label{tab:upsilon}
\begin{ruledtabular}
\begin{tabular}{lccccccc}
$r$ & $0$ & $0.1$ & $0.25$ & $0.5$ & $0.75$ & $0.9$ & $0.95$\\
\hline
$2\zeta(r)$ & $0.666667$ & $0.661659$ & $0.635119$ & $0.536501$ & $0.354397$ & $0.183140$ & $0.106429$\\
$\Upsilon(r)$ & $0.990036$ & $0.982707$ & $0.943844$ & $0.799163$ & $0.530683$ & $0.276163$ & $0.161242$\\
\end{tabular}
\end{ruledtabular}
\end{table}

{Writing Eq.~\eqref{eq:app-Spc} as a contour integral around $[0,1]$ gives}
\begin{equation}
 S_{\rm pc}=\frac{1}{2\pi i}\oint_{\mathcal C}dw\,2f(w)\,\frac{d}{dw}\ln D_\ell(w) ,
 \qquad f(w)=h\bigl(\nu(w;r_0)\bigr) ,
 \label{eq:app-contour}
\end{equation}
{where $\mathcal C$ runs counterclockwise around $[0,1]$ and is pinched at both endpoints. The determinant $D_\ell(w)=\det(w-K)$ has a scalar symbol jumping at $e^{\pm ik_*}$ with exponents $\pm\beta(w)$ [Eq.~\eqref{eq:app_fh-beta}]. For fixed $w\notin[0,1]$ and small enough $k_*$, Theorems~1.5 and~1.8 of Claeys and Krasovsky~\cite{claeysToeplitzDeterminantsMerging2015} give uniformly}
\begin{equation}
 \ln D_\ell(w)=\ell\ln w+\Phi(\ell k_*;w)-2\beta(w)^2\ln\frac{\sin k_*}{k_*}+o(1) ,
 \label{eq:app-CK}
\end{equation}
{where $\Phi(x;w)=\ln\det(1-w^{-1}K_x)$ is the logarithm of the sine-kernel Fredholm determinant (the finite set of excluded $x$ values in Theorem~1.8 is covered directly by the eigenvalue convergence of Sec.~\ref{app:scaling}, since $\det(1-w^{-1}K_x)\neq0$ for $w\notin[0,1]$). At large $x$,}
\begin{equation}
 \Phi(x;w)=2i\beta x-2\beta^2\ln2x
 +2\ln\bigl[G_{\rm B}(1+\beta)\,G_{\rm B}(1-\beta)\bigr]+o(1) ,
 \label{eq:app-Philarge}
\end{equation}
{with $G_{\rm B}$ the Barnes function.}
Inserting Eqs.~\eqref{eq:app-CK} and~\eqref{eq:app-Philarge} into Eq.~\eqref{eq:app-contour} exchanges the limit $\ell\to\infty$ with the contour integral, although the expansion is not uniform where the contour is pinched [Sec.~\ref{app:status}, item (ii)].
{The terms linear in $\ell$ and $x$ drop out because their derivatives have poles only at $w=0,1$, where $f$ vanishes. The remaining terms contribute through their jump across $(0,1)$, where}
\begin{equation}
 \beta(y\pm i0)=\pm\frac12-\frac{i}{2}\,b(y) ,
 \qquad b(y)=\frac1\pi\ln\frac{1-y}{y} .
\end{equation}

{Integrating by parts twice using $\beta(y-i0)^2-\beta(y+i0)^2=ib(y)$ and $b'(y)=-1/[\pi y(1-y)]$ gives the coefficient of $\ln(2x)$,}
\begin{eqnarray}
 \frac{1}{2\pi i}\oint_{\mathcal C}dw\,2f(w)\,\frac{d}{dw}\bigl[-2\beta(w)^2\bigr]
 &=&\frac{1}{2\pi i}\int_0^1dy\,4f'(y)\,\bigl[\beta(y-i0)^2-\beta(y+i0)^2\bigr]\nonumber\\
 &=&\frac{2}{\pi}\int_0^1dy\,f'(y)\,b(y)
 =\frac{2}{\pi^2}\int_0^1dy\,\frac{f(y)}{y(1-y)}
 =2\,\zeta(r_0) ,
 \label{eq:app-c}
\end{eqnarray}
{The $\ln(\sin k_*/k_*)$ term carries the same coefficient. The Barnes term gives}
\begin{equation*}
 \Upsilon(r_0)=\frac{1}{2\pi i}\oint_{\mathcal C}dw\,2f(w)\,\frac{d}{dw}\,
 2\ln\bigl[G_{\rm B}(1+\beta)\,G_{\rm B}(1-\beta)\bigr]
 =-\frac{1}{2\pi i}\int_0^1dy\,4f'(y)\,\mathcal J(y) ,
\end{equation*}
{where $\mathcal J$ is the value of the logarithm below the cut minus its value above. Using $G_{\rm B}(z+1)=\Gamma(z)G_{\rm B}(z)$ gives}
\begin{equation}
 \mathcal J=\ln\frac{G_{\rm B}\bigl(\frac{1-ib}{2}\bigr)\,G_{\rm B}\bigl(\frac{3+ib}{2}\bigr)}
 {G_{\rm B}\bigl(\frac{3-ib}{2}\bigr)\,G_{\rm B}\bigl(\frac{1+ib}{2}\bigr)}
 =\ln\frac{\Gamma\bigl(\frac{1+ib}{2}\bigr)}{\Gamma\bigl(\frac{1-ib}{2}\bigr)}
 =2i\operatorname{Im}\ln\Gamma\Bigl(\frac{1+ib}{2}\Bigr) ,
\end{equation}
{continuous in $b$ with $\mathcal J(0)=0$. Hence}
\begin{equation*}
 \Upsilon(r_0)=-\frac4\pi\int_0^1dy\,f'(y)\,\operatorname{Im}\ln\Gamma\Bigl(\frac{1+ib(y)}{2}\Bigr)
 =-\frac{2}{\pi^2}\int_0^1dy\,\frac{f(y)}{y(1-y)}\,
 \operatorname{Re}\psi\Bigl(\frac{1+ib(y)}{2}\Bigr) ,
\end{equation*}
where the second equality integrates by parts using $\partial_b\operatorname{Im}\ln\Gamma(\frac{1+ib}{2})=\frac12\operatorname{Re}\psi(\frac{1+ib}{2})$, with $\psi$ the digamma function.
All boundary terms vanish because $f=O(y\ln y)$ as $y\to0$ (and likewise as $y\to1$), while $b$ and $\operatorname{Im}\ln\Gamma$ diverge no faster than the square of a logarithm.
Changing variable to $b$, with $y=1/(1+e^{\pi b})$ and $dy=-\pi y(1-y)\,db$, yields Eq.~\eqref{eq:app-upsilon} of the Letter,
\begin{equation*}
 \Upsilon(r_0)=-\frac{2}{\pi}\int_{-\infty}^{\infty}db\;
 \operatorname{Re}\psi\Bigl(\frac{1+ib}{2}\Bigr)\,
 h\Bigl(\nu\Bigl(\frac{1}{1+e^{\pi b}};r_0\Bigr)\Bigr) .
\end{equation*}

{Taking $k_*\to0$ at fixed $x$ eliminates the $\ln(\sin k_*/k_*)$ term and yields Eq.~\eqref{eq:largex} for $x\gg1$. At fixed jump separation, the same steps give $S_{\rm pc}\simeq2\zeta(r_0)\ln(2\ell\sin k_*)+\Upsilon(r_0)$ for $\ell k_*\gg1$.}

\subsection{Unequal overlaps}
\label{app:unequal}

In the piecewise-constant symbol both jumps have the same overlap, because
the complement of the window is connected. Different overlaps $r_\pm$ arise
from the variation of the Bloch states across the window, and belong to the
correction of order $k_*$. Let $r(k;\tau)$ be the overlap of the two
normalized eigenvectors of $\mathcal H_k$ at the path parameter $\tau$,
with the merging point at $\tau_{\rm c}$.  Under (H3), for $r_0>0$, $r_\pm=r(k_0\pm k_*;\tau_{\rm c})+O(k_*^2)=r_0\pm\rho_1k_*+O(k_*^2)$ with
$\rho_1=\partial_kr(k_0;\tau_{\rm c})$,  so that every smooth symmetric function of $r_+$ and $r_-$ differs from its value at $r_0$ by $O(k_*^2)$. At $r_0=0$, the overlap can have a cusp in momentum, but there $r_\pm^2=O(k_*^2)$ and $\zeta$ is a smooth function of $r^2$. In
particular, at fixed $k_*$ the coefficient of the logarithm of the chain,
$\zeta(r_+)+\zeta(r_-)$ [Eq.~\eqref{eq:XR}], equals
$2\zeta(r_0)+O(k_*^2)$. 

\subsection{More bands}
\label{app:multiband}

The derivation uses a single property of the two bands: at each IDP, one
occupied Bloch state is exchanged for another. With $N$ bands of which $M$
are occupied, an IDP is a crossing of the decay rates of the last occupied
band and the first empty one, while the other $M-1$ occupied bands pass
through it smoothly. 
Those $M-1$ states span a subspace $\mathcal S$, occupied on both sides of the IDP, with orthogonal projector $\Pi_{\mathcal S}$.
Because the right eigenvectors of a non-Hermitian Bloch Hamiltonian are not mutually orthogonal, each exchanged state $\bm u_{k_0}^{(\pm)}$ generally has a component inside $\mathcal S$ that is already occupied and must be projected out when forming the occupied-subspace projectors.
Let $\bm u_{k_0}^{(+)}$ and $\bm u_{k_0}^{(-)}$ be the exchanged right eigenvectors occupied outside and inside the window at the merging momentum $k_0$.
The orthogonal projectors onto the occupied subspaces outside and inside the window are then
\begin{equation}
 P=\Pi_{\mathcal S}+\tilde{\bm u}^{(+)}\tilde{\bm u}^{(+)\dagger} ,
 \quad Q=\Pi_{\mathcal S}+\tilde{\bm u}^{(-)}\tilde{\bm u}^{(-)\dagger} ,
 \quad \tilde{\bm u}^{(\pm)}=\frac{(1-\Pi_{\mathcal S})\,\bm u_{k_0}^{(\pm)}}{\|(1-\Pi_{\mathcal S})\,\bm u_{k_0}^{(\pm)}\|} .
\end{equation}
Because both $\tilde{\bm u}^{(\pm)}$ are orthogonal to $\mathcal S$, the piecewise-constant correlation matrix~\eqref{eq:CAstep} splits into independent blocks.
Modes inside $\mathcal S$ have eigenvalue $1$, empty modes orthogonal to both occupied subspaces have eigenvalue $0$, and neither sector contributes to the entropy.
The remaining sector is precisely the two-band problem for $\tilde{\bm u}^{(+)}$ and $\tilde{\bm u}^{(-)}$, governed by the effective overlap
\begin{equation}
 r_{\rm eff}
 =\frac{|\bm u_{k_0}^{(+)\dagger}(1-\Pi_{\mathcal S})\,\bm u_{k_0}^{(-)}|}
 {\|(1-\Pi_{\mathcal S})\bm u_{k_0}^{(+)}\|\,\|(1-\Pi_{\mathcal S})\bm u_{k_0}^{(-)}\|}
 =\bigl[\operatorname{Tr}PQ-(M-1)\bigr]^{1/2} .
 \label{eq:appC-reff}
\end{equation}
Here $r_{\rm eff}$ is the cosine of the single nonzero principal angle between the occupied subspaces on the two sides of the IDP.
Within the piecewise-constant approximation, the two-band result carries over with $r_0$ replaced by $r_{\rm eff}$, which coincides with the bare overlap $|\bm u_{k_0}^{(+)\dagger}\bm u_{k_0}^{(-)}|$ only in special cases.
As for two bands, this reduction is exact for the piecewise-constant symbol and conjectured for the lattice.

\begin{figure*}[t]
 \centering
 \includegraphics{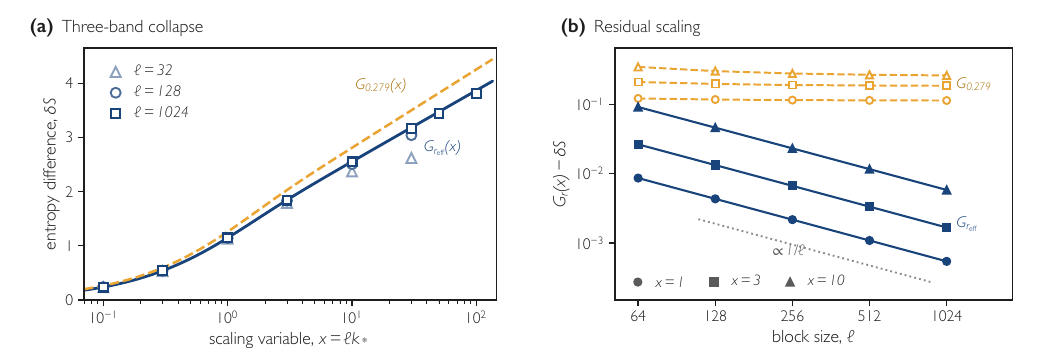}
 \caption{\textbf{Crossover in the three-band model.}
 \textbf{(a)}~Entropy measured from the merged state, $\delta S$, against $x=\ell k_*$ for $\ell=32$ (open triangles), $\ell=128$ (open circles), and $\ell=1024$ (open squares, up to $x=100$), compared with $G_{r_{\rm eff}}(x)$ using the principal-angle overlap $r_{\rm eff}=0.433$ (solid curve) and with $G_{0.279}(x)$ using the bare overlap of the exchanged right eigenvectors (dashed curve).
 \textbf{(b)}~Residuals $G_r(x)-\delta S$ against $\ell$ from $\ell=64$ to $1024$ at $x=1$ (circles), $3$ (squares), and $10$ (triangles): relative to $G_{r_{\rm eff}}(x)$ (solid lines, filled markers) the residual decays as $1/\ell$ (dotted guide, proportional to $k_*$ at fixed $x$), whereas relative to $G_{0.279}(x)$ (dashed lines, open markers) it stays $O(1)$.
 Model and parameters are given in Sec.~\ref{app:multiband}.}
 \label{fig:threeband}
\end{figure*}

We test this prediction in a three-band model obtained by adding a second lossy site $e_j$ to each cell of the sawtooth chain, coupled to $b_j$ with amplitude $g$ and to $a_j$ with amplitude $g'e^{i\phi_e}$, so that $a_j$, $b_j$, and $e_j$ form a triangle threaded by flux $\phi_e$.
In the basis $(a_k,b_k,e_k)$, its Bloch Hamiltonian is
\begin{equation*}
 \mathcal H_k=\begin{pmatrix}-2J\cos k&t_k&g'e^{i\phi_e}\\
 t_k^*&\Delta-i\kappa&g\\ g'e^{-i\phi_e}&g&E_e-i\kappa_e\end{pmatrix},
\end{equation*}
where $t_k$ is the sawtooth coupling of Eq.~\eqref{eq:bloch}, with parameters $J=\Omega=1$, $\eta=0.5$, $\theta=0$, $\kappa=2$, $E_e=-1$, $\kappa_e=0.8$, $g=1$, $g'=0.5$, and $\phi_e=\pi/2$.
We prepare two fermions at every momentum: no-click evolution conserves these occupations and selects the two right eigenvectors with the smallest decay rates, so the IDPs are crossings of the second and third decay rates (fixing only the total particle number would not suffice, because the second decay rate at some momenta exceeds the third at others).
Varying $\Delta$ tunes the two IDPs at $k_-$ and $k_+$ toward each other, with half-separation $k_*=(k_+-k_-)/2$.
Because the flux $\phi_e$ breaks $k\to-k$ symmetry in the decay rates, the two IDPs merge away from zero momentum, at $k_0=0.038558$ for $\Delta_{\rm c}=-1.917367$.
At this merging point, the subspace overlap is $r_{\rm eff}=0.433$, whereas the bare overlap of the two exchanged right eigenvectors is only $0.279$.
As shown in Fig.~\ref{fig:threeband}, for $0.1\le x\le30$ and $128\le\ell\le1024$ the entropy difference $\delta S$ collapses onto $G_{r_{\rm eff}}(x)$ with a residual $G_{r_{\rm eff}}(x)-\delta S>0$ linear in $k_*$: doubling $\ell$ from $512$ to $1024$ reduces this residual by a factor between $1.997$ and $2.001$, down to at most $1.8\times10^{-2}$ (extending to $x=100$ at $\ell=1024$ gives a factor $2.03$ relative to $\ell=512$).
By contrast, the residual $G_{0.279}(x)-\delta S$ relative to the bare-overlap curve falls by at most a factor $1.06$ over the same doubling and remains $0.34$ at $x=30$ and $\ell=1024$.

\subsection{What is proven and what is not}
\label{app:status}

 For the piecewise-constant symbol, the correlation-matrix reduction, eigenvalue map, and determinant factorization [Eqs.~\eqref{eq:CAstep}, \eqref{eq:numap}, and~\eqref{eq:app-Spc}--\eqref{eq:app-detfact}] are exact at every $\ell$, the scaling limit~\eqref{eq:app-limit} is proven for every $x$, and the multi-band extension~\eqref{eq:appC-reff} is exact as well. Two steps remain unproven:
\begin{enumerate}
\item[(i)] \emph{The piecewise-constant approximation (H4).} No theorem
covers block Toeplitz determinants with merging jumps. The theorem of Claeys
and Krasovsky~\cite{claeysToeplitzDeterminantsMerging2015} is for scalar
symbols. Basor, Ehrhardt and
Virtanen~\cite{basorAsymptoticsBlockToeplitz2025} treat matrix symbols with
a finite number of jumps at fixed positions, with no uniformity in their
distance. For fixed $k_*$, the exponent of their Theorem~2.3, evaluated
for the jumps at the two IDPs, gives the coefficient $\zeta(r_+)+\zeta(r_-)$
of Ref.~\cite{xiaoAnomalousEntanglementScaling2026}, which under (H3)
equals the coefficient $2\zeta(r_0)$ of the piecewise-constant symbol up to
$O(k_*^2)$ (Sec.~\ref{app:unequal}); the theorem is not uniform in $k_*$
and does not control the crossover. For scalar symbols with a smooth
factor, the theorem of Ref.~\cite{claeysToeplitzDeterminantsMerging2015}
 shows that the smooth factor contributes a constant [our $S_{\rm m}(\ell)$], explicit terms linear in $k_*$, and a remainder that vanishes as $\ell\to\infty$. This is consistent with the structure we find numerically, $\delta S\simeq G_{r_0}(x)+a(x)k_*$ (Secs.~\ref{app:multiband} and~\ref{app:models}); we expect the matrix case to behave in the same way, and a proof requires a matrix version of the theorem of Ref.~\cite{claeysToeplitzDeterminantsMerging2015}.
\item[(ii)] \emph{Exchange of limits.} The step from the asymptotics of
the scalar determinant $D_\ell(w)$ to the entropy exchanges the limit
$\ell\to\infty$ with an integral along a contour that is pinched at
$w=0,1$, where the expansion is not uniform. This is the same assumption
made by Jin and Korepin for the Fermi
sea~\cite{jinQuantumSpinChain2004}. It is needed only for the statements at $x\to\infty$, namely Eq.~\eqref{eq:largex} and its lattice
version, $S_{\rm pc}\simeq2\zeta(r_0)\ln(2\ell\sin k_*)+\Upsilon(r_0)$ for
$\ell k_*\gg1$, and not for
the scaling limit~\eqref{eq:app-limit}.  
\end{enumerate}

\section{Numerical tests of the crossover}
\label{app:models}

\subsection{Sawtooth chain}
\label{app:appC-collapse}

Here we summarize the numbers behind Fig.~\ref{fig:collapse} (computed as described in Sec.~\ref{app:numerics}): the collapse on the annihilation path and at eight further parameter sets of the sawtooth chain.

\emph{Annihilation path.} We test the six overlaps $r_0=0.1$, $0.25$, $0.5$, $0.75$, $0.9$ and $0.95$ over $0.05\le x\le100$ for block sizes $64\le\ell\le2048$ (and $\ell=4096$ at selected values of $x$), keeping only points whose half-separation $k_*=x/\ell$ lies inside the two-IDP region of Sec.~\ref{app:sawtooth}. At $r_0=0.5$, the ratio of the residuals $\delta S-G_{r_0}(x)$ at $\ell=2048$ and $4096$ lies between $1.997$ and $2.000$ for $x\le20$, and the rescaled residuals $[\delta S-G_{r_0}(x)]/k_*$ at different $\ell$ agree within $6\%$ for $\ell\ge64$ and $2.3\%$ for $\ell\ge256$. Over this grid, $|\delta S-G_{r_0}(x)|<2.5\,k_*$. Writing the residual as $a(x)k_*$, we find that $a(x)$ is negative and of order one: at $r_0=0.5$ it plateaus near $-0.90$ for $x\gtrsim15$, while at small $x$ its magnitude grows. At fixed $x$, the residual vanishes linearly in $k_*$ as $\ell$ increases. At fixed $\ell$, it also vanishes as $x\to0$. With two IDPs, the finite-size estimate $b_\ell=[S(2\ell)-S(\ell)]/\ln2$ of the $\ln\ell$ coefficient [Fig.~\ref{fig:collapse}(c)] agrees with $[G_{r_0}(2x)-G_{r_0}(x)]/\ln2$ to within $2\times10^{-3}$ for $k_*\le0.03$; beyond the merging point the entropy is independent of $\ell$ to within $4\times10^{-9}$, confirming the area law.

\emph{Other parameters.} At $(\eta,\theta,J/\Omega)=(0.3,\pi/3,1)$, $(0.8,\pi/4,1)$, $(0.5,0,0.5)$ and $(0.5,\pi/2,2)$, each evaluated at $r_0=0.3$ and $0.7$, the residual is again linear in $k_*$: doubling $\ell$ from $512$ to $1024$ gives a residual ratio between $1.9738$ and $2.0012$ for $x\le20$, with $a(1)$ ranging between $-1.33$ and $-0.53$.

\subsection{Other two-band lattices}
\label{app:appG-lattices}

Here we test the claim that the crossover depends on the model only through
the overlap $r_0$. We consider ten cases in six two-band lattices: the
sawtooth chain at four values of $(\eta,\theta)$, one of them that of the
Letter, and five other lattices, one of them at two parameter sets. Three
of the ten cases are also computed with a second choice of the unit cell,
which gives thirteen data sets. In each of them we compute the entropy at
the annihilation of two IDPs exactly as for the sawtooth chain. All models are specified by the traceless part of their Bloch
Hamiltonian,
$\mathcal{M}_k=\bigl(\begin{smallmatrix}d_k&\alpha_k\\ \beta_k&-d_k\end{smallmatrix}\bigr)$,
and, for each of them, a parameter is tuned so that two IDPs sit at
$k_0\pm k_*$ and merge at $k_0$, where the two eigenvectors of
$\mathcal H_{k_0}$ have the overlap $r_0$. The trace of
$\mathcal H_k$ shifts both eigenvalues by the same amount: it changes
neither the eigenvectors nor which of them decays more slowly, and hence not the symbol, as long as its imaginary part does not depend on $k$. We assume this condition throughout, since otherwise the no-click state need not fill one mode per momentum (Sec.~\ref{app:sawtooth}).

In all cases the entropy collapses onto $G_{r_0}(x)$ with a residual linear
in $k_*$, as in Fig.~\ref{fig:collapse}, while the entropy of the merged
state and the coefficient $a(x)$ of the residual depend on the model. This
is the numerical support for Eq.~\eqref{eq:G} beyond the sawtooth chain of
the Letter.

\emph{Chain with bond loss.} The most extensive test is a dimerized chain with sites $a_j$, $b_j$,
intracell hopping $J_1$, intercell hopping $J_2$, staggered potential
$\pm\Delta$, and one loss operator per intercell bond,
$\hat L_j=\sqrt{\kappa_{\rm bond}}\,(\hat b_j-e^{i\phi}\hat a_{j+1})$,
which removes a fermion from a superposition of the two sites of the
bond. Its Bloch Hamiltonian has
\begin{equation}
 d_k=\Delta,\qquad
 \alpha_k=J_1+\Bigl(J_2+\frac{i\kappa_{\rm bond}}{2}e^{-i\phi}\Bigr)e^{-ik},\qquad
 \beta_k=J_1+\Bigl(J_2+\frac{i\kappa_{\rm bond}}{2}e^{i\phi}\Bigr)e^{ik} .
\end{equation}
For $J_2=J_1\cos k_*/\cos\phi$ two IDPs sit at $k_0\pm k_*$ with
$k_0=\pi-\phi$, and they merge at $k_0$ with overlap
$r_0=\kappa_{\rm bond}/[2(\Delta^2+J_1^2\tan^2\phi)^{1/2}]$.

This loss is what a lossy site leaves after adiabatic elimination, if the
site has zero energy and the term $-i\kappa'$ in the effective Hamiltonian
(loss rate $2\kappa'$), and is coupled to $b_j$ and $a_{j+1}$ with
amplitudes $g$ and $-ge^{i\phi}$: for $\kappa'$ large compared with $g$
and with the energies of the chain, $\kappa_{\rm bond}=2g^2/\kappa'$. The
phase $\phi$ is then a flux through a loop that contains the lossy site,
as $\theta$ in the sawtooth chain. We have checked the elimination on the
three-band Bloch Hamiltonian at $J_1=\Delta=1$, $J_2=0.8$, $\phi=\pi/4$ and
$\kappa_{\rm bond}=\sqrt2$: the largest distance, over $k$, between its two
slowly decaying eigenvalues and the eigenvalues of the two-band Bloch
Hamiltonian decreases as $3.0/\kappa'$.

At $J_1=\Delta=1$, $\phi=\pi/4$, and the six overlaps of Fig.~\ref{fig:collapse}, the entropy of this chain
collapses onto $G_{r_0}(x)$ with a residual linear in $k_*$.

\emph{Comparison across models.}  Table~\ref{tab:models} compares all thirteen data sets side by side at $r_0=0.5$ and $0.8$, for block sizes $\ell$ between $128$ and $1024$ ($2048$ at $x=1$ and $8$). The six models and their parameterizations are as follows.
\begin{itemize}
\item \emph{Sawtooth chain} with $J=\Omega=1$ at
$(\eta,\theta)=(\frac12,\frac\pi2)$ (the Letter), $(\frac12,0)$,
$(0.8,\frac\pi3)$ and $(0.3,\frac{2\pi}3)$, on the analog of the
annihilation path: $\kappa=2r_0|t_0|$ and $\Delta=-2J\cos k_*$, with the
merging point at $k_0=0$. The case of the Letter is also computed in the
unit cell $(b_j,a_{j+1})$, in which $t_k\to e^{ik}t_k$.
\item \emph{Chain with lossy side sites}: the sawtooth chain at $\eta=0$,
where $t_k=\Omega$ and each lossy site is attached to a single site of the
chain; $J=\Omega=1$, $\kappa=2r_0\Omega$ and $\Delta=-2J\cos k_*$.
\item \emph{Ladder}: $d_k=\delta_0+i(\cos k-\cos k_*)$, $\alpha_k=c_0$ and
$\beta_k=0$, with $\delta_0=1$ and $c_0=2\delta_0r_0/(1-r_0^2)^{1/2}$;
$k_0=0$.
\item \emph{Model of Eq.~(S7) of
Ref.~\cite{xiaoAnomalousEntanglementScaling2026}}, with a shift that moves
the IDPs: $d_k=D+iv(\cos k-\cos k_*)$ and $\alpha_k=\beta_k=ir_0D$, with
$D=v=1$; $k_0=0$.
\item \emph{Non-Hermitian SSH chain} of
Ref.~\cite{xiaoAnomalousEntanglementScaling2026} with a complex staggered
potential: $d_k=m+iu$, $\alpha_k=t_1e^{-g_1}+t_2e^{g_2}e^{-ik}$ and
$\beta_k=t_1e^{g_1}+t_2e^{-g_2}e^{ik}$, with $t_1=t_2=1$,
$g_1=\operatorname{arsinh}\sqrt{0.8}$, $g_2=0$, $u=\sqrt{0.4}$ for
$r_0=0.5$ and  $u\simeq1.169$ for $r_0=0.8$, and $m=m_{\rm c}\cos k_*$ with
$m_{\rm c}=t_1t_2\sinh(g_1+g_2)/u$. The IDPs sit at $\pi/2\pm k_*$.
\item \emph{Chain with bond loss} introduced above, with
$J_1=1$, $\phi=\pi/4$ and $\Delta=1$ or $0$, in the unit cell $(a_j,b_j)$
and in the unit cell on the lossy bond, $(b_j,-a_{j+1})$; $k_0=3\pi/4$.
\end{itemize}
{In all thirteen data sets of Table~\ref{tab:models}, the entropy collapses onto $G_{r_0}(x)$ with a residual linear in $k_*$, while the merged-state entropy $S_{\rm m}$ and the coefficient $a(x)$ vary widely. The size of $a(x)$ is not set by the overlap splitting $\rho_1$ across the window ($r_\pm=r_0\pm\rho_1 k_*$): even models with $\rho_1=0$ have nonzero $a(x)$. Changing the unit cell shifts the real-space boundary of the block so that it cuts different bonds. In momentum space, this amounts to conjugating the symbol by a smooth unitary, which leaves the IDPs, their overlaps, and $G_{r_0}$ unchanged while modifying $S_{\rm m}$ and $a(x)$.}

\begin{table*}[t]
\caption{Universality of the crossover. For each case and overlap
$r_0$: the derivative $\rho_1$ of the overlap across the window, defined by
$r_\pm=r_0\pm\rho_1k_*$; the entropy $S_{\rm m}$ of the merged state; the
coefficient $a(x)$ of the residual $\delta S-G_{r_0}(x)\simeq a(x)k_*$ at
$x=1$ and $8$, extrapolated to $\ell\to\infty$; the ratio of the residuals at $\ell=512$ and $1024$, at
$x=1$; and the largest residual at $\ell=1024$ for $x\le32$. The models and their parameters are listed in Sec.~\ref{app:appG-lattices}.}
\label{tab:models}
\begin{ruledtabular}
\begin{tabular}{lcccccc}
model & $r_0$ & $\rho_1$ & $S_{\rm m}$ & $a(1)$, $a(8)$ & ratio & max residual\\
\hline
sawtooth $(\frac12,\frac\pi2)$ [Letter] & 0.5 & $-0.200$ & 0.62494 & $-0.836$, $-0.901$ & 1.9992 & $2.8\times10^{-2}$\\
 & 0.8 & $-0.320$ & 0.68775 & $-0.732$, $-0.787$ & 1.9987 & $2.5\times10^{-2}$\\
same, cell $(b_j,a_{j+1})$ & 0.5 & $-0.200$ & 0.95890 & $-1.217$, $-1.296$ & 1.9994 & $4.0\times10^{-2}$\\
 & 0.8 & $-0.320$ & 0.90623 & $-0.972$, $-1.034$ & 1.9991 & $3.3\times10^{-2}$\\
sawtooth $(\frac12,0)$ & 0.5 & 0 & 0.56375 & $-0.757$, $-0.812$ & 1.9994 & $2.5\times10^{-2}$\\
 & 0.8 & 0 & 0.56946 & $-0.599$, $-0.643$ & 1.9989 & $2.0\times10^{-2}$\\
sawtooth $(0.8,\frac\pi3)$ & 0.5 & $-0.142$ & 0.75321 & $-0.894$, $-0.956$ & 1.9995 & $3.0\times10^{-2}$\\
 & 0.8 & $-0.227$ & 0.77367 & $-0.764$, $-0.815$ & 1.9992 & $2.6\times10^{-2}$\\
sawtooth $(0.3,\frac{2\pi}3)$ & 0.5 & $-0.164$ & 0.48415 & $-0.713$, $-0.772$ & 1.9986 & $2.4\times10^{-2}$\\
 & 0.8 & $-0.263$ & 0.55741 & $-0.507$, $-0.555$ & 1.9973 & $1.7\times10^{-2}$\\
lossy side sites & 0.5 & 0 & 0.40556 & $-0.704$, $-0.760$ & 1.9988 & $2.3\times10^{-2}$\\
 & 0.8 & 0 & 0.43648 & $-0.484$, $-0.527$ & 1.9974 & $1.6\times10^{-2}$\\
ladder & 0.5 & 0 & 0.32611 & $-0.364$, $-0.396$ & 1.9985 & $1.2\times10^{-2}$\\
 & 0.8 & 0 & 0.53431 & $-0.338$, $-0.370$ & 1.9985 & $1.1\times10^{-2}$\\
Ref.~\cite{xiaoAnomalousEntanglementScaling2026}, Eq.~(S7), shifted & 0.5 & 0 & 0.11728 & $-0.126$, $-0.137$ & 1.9974 & $4.1\times10^{-3}$\\
 & 0.8 & 0 & 0.28306 & $-0.116$, $-0.136$ & 1.9925 & $3.8\times10^{-3}$\\
non-Hermitian SSH & 0.5 & $+0.140$ & 0.38687 & $-0.520$, $-0.557$ & 1.9998 & $1.8\times10^{-2}$\\
 & 0.8 & $+0.317$ & 0.57881 & $-0.840$, $-0.894$ & 2.0001 & $2.9\times10^{-2}$\\
bond loss, $\Delta=1$ & 0.5 & $+0.250$ & 0.66461 & $-1.223$, $-1.302$ & 2.0008 & $4.2\times10^{-2}$\\
 & 0.8 & $+0.400$ & 0.72800 & $-1.089$, $-1.157$ & 2.0012 & $3.8\times10^{-2}$\\
same, cell on the lossy bond & 0.5 & $+0.250$ & 0.54610 & $-0.962$, $-1.028$ & 1.9996 & $3.2\times10^{-2}$\\
 & 0.8 & $+0.400$ & 0.61803 & $-0.947$, $-1.009$ & 2.0001 & $3.3\times10^{-2}$\\
bond loss, $\Delta=0$ & 0.5 & $+0.500$ & 1.37716 & $-2.066$, $-2.183$ & 2.0005 & $7.0\times10^{-2}$\\
 & 0.8 & $+0.800$ & 1.34975 & $-2.181$, $-2.297$ & 2.0013 & $7.9\times10^{-2}$\\
same, cell on the lossy bond & 0.5 & $+0.500$ & 0.73416 & $-1.375$, $-1.472$ & 1.9995 & $4.7\times10^{-2}$\\
 & 0.8 & $+0.800$ & 0.76328 & $-1.652$, $-1.760$ & 2.0007 & $6.1\times10^{-2}$\\
\end{tabular}
\end{ruledtabular}
\end{table*}

\section{Merging at an exceptional point}
\label{app:ep}

If $\kappa\to2|t_0|$ as $k_*\to0$, the two IDPs merge at an EP, where the
two eigenvectors of $\mathcal H_{k_0}$ coalesce (Sec.~\ref{app:sawtooth}).
In the Letter this is the end point of the line of annihilations. Here we
collect the results that hold without approximation: the overlap at an IDP
of a general two-band model, the two kinds of EP, and the way in which the
coefficient of $\ln\ell$ vanishes. We do not address the crossover of a
finite block. The piecewise-constant approximation, built on the
eigenvectors at the merging point, has $P=Q$ at an EP and predicts no
crossover, because it ignores how the jumps shrink; the crossover then
depends on the kind of EP and on the path, and we leave it to future work.

Throughout, $\mathcal{M}_k$ is the traceless part of the $2\times2$ Bloch
Hamiltonian, $\lambda_k^2=-\det \mathcal{M}_k$,
$\|\mathcal{M}\|_F^2=\operatorname{Tr}\mathcal{M}^\dagger \mathcal{M}$, and $\mathcal{M}_0$ is the value of $\mathcal{M}_k$
at the EP, at momentum $k_0$. The occupied Bloch state $\bm u_k$ is the
right eigenvector of $\mathcal{M}_k$ whose eigenvalue $z_k=\pm\lambda_k$ has
$\operatorname{Im}z_k\ge0$ (Sec.~\ref{app:sawtooth}), and $P(k)=\bm u_k\bm u_k^\dagger$ is the orthogonal projector onto this right eigenvector. Numerical values refer to the sawtooth
chain with $J=\Omega=1$ and $\Delta=-2J\cos k_*$.

\subsection{Overlap at an imaginary Dirac point of a two-band model}
\label{app:appD-overlap}

\begin{figure*}[t]
 \centering
 \includegraphics{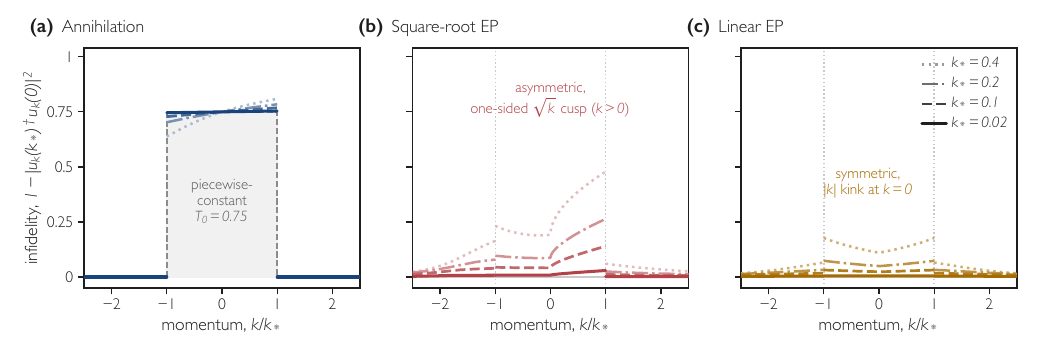}
 \caption{\textbf{Bloch-state infidelity profile: annihilation versus merging at an EP.}
 Infidelity $1-|\bm u_k(k_*)^\dagger\bm u_k(0)|^2$ between the occupied Bloch state of the infinite sawtooth chain with two IDPs at $\pm k_*$ and that at the merging point ($k_*=0$), against $k/k_*$ for $k_*=0.4$, $0.2$, $0.1$, and $0.02$ [dotted to solid, legend in~(c)] along the three paths of Table~\ref{tab:paths} ($J=\Omega=1$, $\eta=1/2$).
 \textbf{(a)}~Annihilation path ($r_0=1/2$, as in Fig.~\ref{fig:picture}(a) of the Letter): as $k_*\to0$, the profile converges to the flat piecewise-constant box of height $T_0=1-r_0^2=0.75$ (shaded, dashed edges at $k/k_*=\pm1$).
 \textbf{(b)}~Square-root-EP path ($\theta=\pi/2$, asymmetric with a one-sided $\sqrt{k}$ cusp for $k\to0^+$ from the cross term with $z_k(k_*)$) and \textbf{(c)}~linear-EP path ($\theta=0$, symmetric with a $|k|$ kink at $k=0$): vertical dotted lines mark $k=\pm k_*$; both the interior profile and the jumps at $k=\pm k_*$ shrink toward zero as $k_*\to0$, showing why the piecewise-constant approximation breaks down at an EP.}
 \label{fig:ep-infidelity}
\end{figure*}

For any $2\times2$ Bloch Hamiltonian, the overlap $r$ of the two states
exchanged at an IDP obeys
\begin{equation}
 T\equiv1-r^2=\frac{4\varepsilon^2}{\|\mathcal{M}\|_F^2+2\varepsilon^2} ,
 \label{eq:rEP}
\end{equation}
where $\mathcal{M}$ is the traceless part of the Bloch Hamiltonian at the IDP,
$\pm\varepsilon$ are its eigenvalues, with $\varepsilon>0$, and
$\|\mathcal{M}\|_F^2=\operatorname{Tr}\mathcal{M}^\dagger \mathcal{M}$.  Equation~\eqref{eq:rEP} follows by bringing $\mathcal M$ to upper-triangular form via the Schur decomposition. In the
sawtooth chain at an IDP,
$\mathcal{M}=\bigl(\begin{smallmatrix}i\kappa/2&t\\t^*&-i\kappa/2\end{smallmatrix}\bigr)$
with $t=t_{\pm k_*}$, so that $\|\mathcal{M}\|_F^2=2|t|^2+\kappa^2/2$ and
$\varepsilon^2=|t|^2-\kappa^2/4$; Eq.~\eqref{eq:rEP} then gives
$1-r^2=\varepsilon^2/|t|^2$, i.e., Eq.~\eqref{eq:overlap}. Near an EP,
$\varepsilon\to0$ while $\mathcal{M}$ tends to $\mathcal{M}_0\neq0$, a nilpotent matrix
($\mathcal{M}_0^2=0$), and $T=(4\varepsilon^2/\|\mathcal{M}_0\|_F^2)
[1+O(\varepsilon^2)+O(\|\mathcal{M}-\mathcal{M}_0\|_F)]$. In the sawtooth chain
$\|\mathcal{M}_0\|_F^2=4|t_0|^2$, which is $5$ at the end point of the
square-root-EP path and $9$ at the end point of the linear-EP path. As two
IDPs approach an EP, the jumps of the symbol, of size $T_\pm^{1/2}$,
therefore shrink in proportion to $\varepsilon_\pm$. On the two EP paths
of Table~\ref{tab:paths}, $\varepsilon_\pm^2\propto\sin k_*$, and the jumps shrink as $k_*^{1/2}$ [Fig.~\ref{fig:three}(d)]. Figure~\ref{fig:ep-infidelity} compares the resulting Bloch-state infidelity profile across the momentum window against annihilation, showing directly how both the shrinking jumps and the non-flat interior break the piecewise-constant approximation at an EP (Sec.~\ref{app:appD-kinds}).

\subsection{Bloch states near an exceptional point}
\label{app:appD-kinds}

\emph{Two kinds of EP.} At the EP ($k_*=0$), with $k$ measured from
$k_0$,
\begin{equation}
 \lambda_k^2=A_1k+A_2k^2+O(k^3) ;
 \label{eq:lamexp}
\end{equation}
for the sawtooth chain $A_1$ and $A_2$ are given in
Eq.~\eqref{eq:app_sawtooth-lamexact}, with $\kappa=2|t_0|$. If
$A_1\neq0$, then $\lambda_k\simeq(A_1k)^{1/2}$: a square-root EP. If
$A_1=0$ and $A_2\neq0$, then $\lambda_k\simeq\pm A_2^{1/2}k$: a linear EP.
Reference~\cite{yiExceptionalEntanglementNonHermitian2023} calls them
$k$-square-root-type and $k$-linear-type EPs; see also
Ref.~\cite{riveroAnalysisDiracExceptional2023} for EPs classified by the
dispersion around them.

\emph{Symmetry.} If there is an invertible matrix $V$ such that
$\mathcal{M}_{k_0-k}=V\mathcal{M}_{k_0+k}V^{-1}$, or $\mathcal{M}_{k_0-k}=V\mathcal{M}_{k_0+k}^TV^{-1}$, for all
$k$, then $\lambda_k^2=-\det \mathcal{M}_k$ is even in $k-k_0$ and $A_1=0$. For
$k_0=0$ or $\pi$ the second condition with $V=\openone$ is reciprocity,
$\mathcal{M}_{-k}=\mathcal{M}_k^T$. In the sawtooth chain, $\mathcal H_{-k}=\mathcal H_k^T$
holds if and only if $t_{-k}=t_k^*$, that is, for $\theta=0$ or $\pi$
($\eta\neq0$). Accordingly, $\lambda_k^2$ depends on $k$ through
$\omega_k$, which is even, and through
$|t_k|^2=\Omega^2[1+\eta^2+2\eta\cos(\theta-k)]$, which (for $\eta\neq0$) is even if and only if $\sin\theta=0$, and $A_1=\partial_k|t_k|^2|_{k=0}=2\eta\Omega^2\sin\theta$.

\emph{Infidelity near an EP.} Near a square-root EP all Bloch states are close to the coalesced eigenvector of $\mathcal{M}_0$, and to leading order the infidelity of two of them depends only on their eigenvalues,
\begin{equation}
 1-|\bm u_k^\dagger\bm u_{k'}|^2\simeq\frac{|z_k-z_{k'}|^2}{\|\mathcal{M}_0\|_F^2} .
 \label{eq:app-fidelity}
\end{equation}
The dependence of $\mathcal{M}_k$ on $k$ adds analytic corrections of order
$|k-k_0|$, which are subleading where $z_k$ is of order $|k-k_0|^{1/2}$,
i.e., near a square-root EP. At an IDP, $z\to-z$ with $z^2=\varepsilon^2$,
and Eq.~\eqref{eq:app-fidelity} gives back
$T\simeq4\varepsilon^2/\|\mathcal{M}_0\|_F^2$. At a square-root EP,
$z_k\simeq[A_1(k-k_0)]^{1/2}$, and with
$\|P(k)-P(k')\|_F^2=2(1-|\bm u_k^\dagger\bm u_{k'}|^2)$ we obtain the cusp
of the occupied Bloch state,
\begin{equation}
 \|P(k)-P(k_0)\|_F\simeq\frac{(2|A_1(k-k_0)|)^{1/2}}{\|\mathcal{M}_0\|_F} ,
 \label{eq:appD-cusp}
\end{equation}
which we have checked numerically to $2\times10^{-4}$ at
$|k-k_0|=10^{-6}$.

\subsection{Coefficient near $r=1$ and law for the coefficient}
\label{app:appD-slope}

\begin{figure*}[t]
 \centering
 \includegraphics{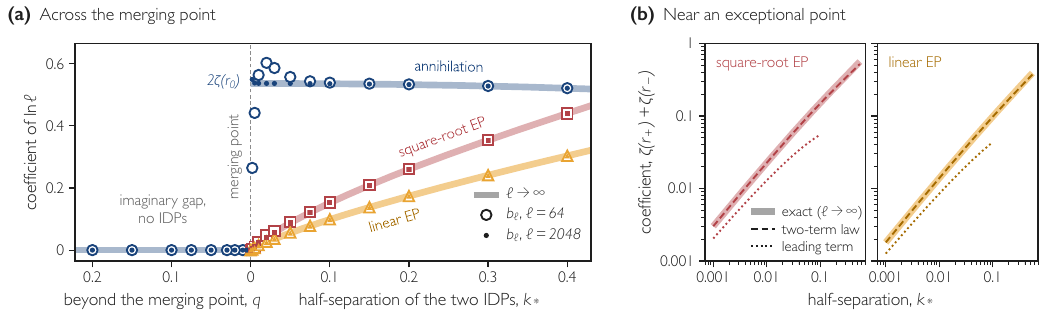}
 \caption{\textbf{Abrupt versus continuous disappearance of the
 logarithm.} \textbf{(a)}~Coefficient of $\ln\ell$ against $k_*$ (two
 IDPs) and, beyond the merging point of the annihilation path, against
 $q$. Thick lines: $\ell\to\infty$, that is, $\zeta(r_+)+\zeta(r_-)$ with
 two IDPs and zero without. Markers: finite-size estimates
 $b_\ell=[S(2\ell)-S(\ell)]/\ln2$ for $\ell=64$ (open) and $\ell=2048$
 (filled). \textbf{(b)}~The two EP paths on logarithmic axes: exact ($\ell\to\infty$) $\zeta(r_+)+\zeta(r_-)$ (thick tinted lines), the two-term law~\eqref{eq:slopeEP} including $b_0$ (dashed), and the leading logarithmic term alone ($b_0=0$) (dotted). Parameters:
 $J=\Omega=1$, $\eta=1/2$, on the paths of Table~\ref{tab:paths}, with
 $r_0=1/2$ on the annihilation path.}
 \label{fig:slope}
\end{figure*}

Both IDPs persist up to the merging point, so the entropy of a block much
longer than $1/k_*$ grows as $[\zeta(r_+)+\zeta(r_-)]\ln\ell$
[Eq.~\eqref{eq:XR}]. Near $r=1$, Eq.~\eqref{eq:B} gives
\begin{equation}
 \zeta(r)=\frac{T}{\pi^2}\Bigl[\ln\frac1T+3\Bigr]
 +O\Bigl(T^2\ln\frac1T\Bigr) ,
 \label{eq:Bnear1}
\end{equation}
the first term of an exact expansion of $\zeta(r)$ in powers of $T=1-r^2$
and $\ln(1/T)$. The coefficient of
each IDP thus vanishes as $T\ln(1/T)$, that is, as
$\varepsilon^2\ln(1/\varepsilon^2)$ by Eq.~\eqref{eq:rEP}, whatever the
path. The coefficient of $\ln\ell$ is therefore continuous at a merging at
an EP,  where it vanishes with infinite slope as a function of $T$ (and of $k_*$ on the two EP paths of Table~\ref{tab:paths}, where $T\propto k_*$), whereas at an annihilation it stays at $2\zeta(r_0)$ up to the merging point and then drops to zero [Fig.~\ref{fig:slope}(a)]. An IDP can also disappear without merging with another one, at an EP at fixed momentum~\cite{liUniversalMechanismEntanglement2026}.

On a path through an EP on which $T_\pm=c_\pm k_*+O(k_*^2)$, Eq.~\eqref{eq:Bnear1} gives
\begin{equation}
 \zeta(r_+)+\zeta(r_-)=\frac{\mu k_*}{\pi^2}
 \Bigl[b_1\ln\frac1{\mu k_*}+b_0\Bigr]\bigl[1+O(k_*)\bigr] ,
 \label{eq:slopeEP}
\end{equation}
with constants that depend on the kind of EP and on the path.

 \emph{Square-root EP.} Inside the wedge $\varepsilon_0^2>|A_1|k_*$ (Sec.~\ref{app:sawtooth}), a linear approach $\varepsilon_0^2\simeq s|A_1|k_*$ ($s>1$) gives splittings $(s\pm1)|A_1|k_*$ and hence infidelities $T_\pm\simeq(s\pm1)\mu k_*$ with $\mu=4|A_1|/\|\mathcal{M}_0\|_F^2$; summing Eq.~\eqref{eq:Bnear1} yields Eq.~\eqref{eq:slopeEP} with
\begin{equation}
 \mu=\frac{4|A_1|}{\|\mathcal{M}_0\|_F^2},\qquad b_1=2s,\qquad
 b_0=6s-(s+1)\ln(s+1)-(s-1)\ln(s-1) .
 \label{eq:appD-b0}
\end{equation}
On the square-root-EP path, $s=2$, $A_1=1$ and $\|\mathcal{M}_0\|_F^2=5$, so that
$\mu=4/5$, $b_1=4$ and $b_0=12-3\ln3=8.704$.

\emph{Linear EP.} For a reciprocal chain ($\theta=0$ or $\pi$), $\varepsilon_+^2=\varepsilon_-^2$ and $T_+=T_-$. On a path with $T_\pm\simeq\mu k_*$, $b_1=2$ and $b_0=6$,
whatever $\mu$. On the linear-EP path, $\varepsilon_\pm^2=2\sin k_*$ and
$\|\mathcal{M}_0\|_F^2=9$, so that $\mu=8/9$.

On the two EP paths of Table~\ref{tab:paths} (and on four additional paths at $(\eta,\theta)=(0.3,\pi/3)$ with $s=2,4$ and at $(\eta,\theta)=(0.8,0)$ with $\varepsilon_\pm^2=\sin k_*$ and $2\sin k_*$), the two-term law~\eqref{eq:slopeEP} agrees with the exact coefficient $\zeta(r_+)+\zeta(r_-)$ to relative error $O(k_*)$, at most $1.6\times10^{-2}$ at $k_*=0.1$ and $1.7\times10^{-4}$ at $k_*=10^{-3}$. Both terms are needed, since the leading logarithm alone is off by $26\%$ to $65\%$ for $10^{-3}\le k_*\le0.1$ [see also Fig.~\ref{fig:slope}(b)]. Finite-size estimates $b_\ell=[S(2\ell)-S(\ell)]/\ln2$ confirm the logarithmic growth on both EP paths: for $k_*\ge0.005$ and $64\le\ell\le2048$, $b_\ell$ agrees with $\zeta(r_+)+\zeta(r_-)$ within $1.3\%$ for $\ell k_*\ge5$ and within $10^{-3}$ ($0.1\%$) in relative terms for $\ell k_*\ge20$ [Fig.~\ref{fig:slope}(a)].

{\emph{Paths with $\varepsilon^2\propto k_*^2$.} For a reciprocal chain ($\theta=0$ or $\pi$), $A_1=0$ gives a linear EP ($\lambda_k\propto k$) with $\varepsilon_+^2=\varepsilon_-^2\equiv\varepsilon^2$ and removes the wedge constraint of Sec.~\ref{app:sawtooth}, so nothing ties $\varepsilon^2$ linearly to $k_*$. Since $\Delta+2J\simeq Jk_*^2$, approaching the linear EP along a straight line in the $(\Delta,\kappa)$ plane inside the two-IDP region gives $\varepsilon^2\propto k_*^2$ and $T\propto k_*^2$; by Eq.~\eqref{eq:Bnear1}, the logarithmic coefficient then vanishes as $k_*^2\ln(1/k_*)$ with zero slope in $k_*$, in contrast to the tangent paths of Table~\ref{tab:paths} ($2|t_0|-\kappa\propto k_*$). We verified this along three such paths at $\eta=1/2$ ($\theta=0$ with $\kappa^2/4=|t_{k_*}|^2-c\,\Omega^2k_*^2$ for $c=1,4$, and $\theta=\pi$ at fixed $\kappa=\Omega$), where $b_\ell$ at $\ell=1024$ matches $\zeta(r_+)+\zeta(r_-)$ within $5\times10^{-4}$ for $0.05\le k_*\le0.1$.}

\section{Post-selection, relaxation, and observables}
\label{app:physical}

Our results concern the entanglement entropy of post-selected trajectories in which no clicks are detected. Here we discuss the cost of the post-selection and the relaxation time scales, and which observables display the crossover more directly. Unless stated
otherwise, we use the annihilation path of the sawtooth chain at $r_0=0.5$
($\theta=\pi/2$, $\kappa=1.118J$; Table~\ref{tab:paths}), with $J=\Omega=1$
and $\eta=1/2$. Beyond the merging point we write $k_*^2=-q^2$, with
$\Delta=-2J\cosh q$.

\subsection{Post-selection and relaxation}
\label{sec:postselection}

The no-click state is reached at long times from a generic initial state with one
particle per unit cell, e.g., all chain sites filled
(Sec.~\ref{app:sawtooth}). For loss, ``no click'' is then the same event
as ``no particle lost'', i.e., finding $N=L$ particles at the end.
{The approach is controlled by the decay-rate difference Eq.~\eqref{eq:universal}, which sets the width $\Delta k(t)$ of the unrelaxed momentum window where $[\Gamma_-(k)-\Gamma_+(k)]\,t\lesssim1$:
\[
 \Delta k(t)\sim\begin{cases}
  (\mathcal Dk_*t)^{-1} & \text{(two IDPs: linear crossings at $\pm k_*$),}\\
  (\mathcal Dt)^{-1/2}  & \text{(merging point: quadratic touching at $k=0$).}
 \end{cases}
\]
With two IDPs, smoothing the jumps over $\Delta k$ shifts interior eigenvalues of $C_A$ by $O(\ell\Delta k)$, giving algebraic $\ell/(\mathcal Dk_*t)$ relaxation. At the merging point, the unrelaxed pocket has scaled width $\ell\Delta k\sim u^{-1/2}$ with $u=\mathcal Dt/\ell^2$. The corresponding relaxation time scales as $\ell^2/\mathcal D$.

Beyond the merging point, $\operatorname{Im}\lambda_k\simeq\mathcal D(k^2+q^2)$ opens the imaginary gap $2\mathcal Dq^2$ and relaxation is exponential. At each momentum, the relative amplitude on the faster mode evolves as $e^{2i\lambda_kt}$, contributing linear terms (rate $2\mathcal Dq^2$, phase $2\operatorname{Re}\lambda_k t$) and quadratic terms (rate $4\mathcal Dq^2$) to the entropy, giving the small-$q$ relaxation rate
\[
 \Gamma_{\rm rel}=\begin{cases}
  4\mathcal Dq^2 & \text{(nonreciprocal, $A_1\neq0$: linear term dephases),}\\
  2\mathcal Dq^2 & \text{(reciprocal, $A_1=0$: oscillates at $2\varepsilon_0$).}
 \end{cases}
\]
For $A_1\neq0$, the term linear in $k$ in $\operatorname{Re}\lambda_k$ causes the oscillatory contribution to dephase under momentum integration. For $A_1=0$, $\operatorname{Re}\lambda_k=\varepsilon_0+O(k^2)$ and the oscillations persist at leading order.}
The inverse imaginary gap thus sets the relaxation time to reach the no-click state, not the decay length of the spatial correlations [Fig.~\ref{fig:relaxation}(b)].

The probability that no
click occurs up to time $t$ decays at late times as
\begin{equation}
 p_0(t)\sim e^{-\Gamma_{\rm nc} Lt},
 \qquad
 \Gamma_{\rm nc}=\kappa-2\int_{-\pi}^{\pi}\frac{dk}{2\pi}\operatorname{Im}\lambda_k
 =2\kappa\,\bar n_b ,
 \label{eq:p0}
\end{equation}
where $\Gamma_{\rm nc}$ is the no-click decay rate per cell, $L$ the number of unit cells and $\bar n_b$ the mean occupation of a lossy site in the no-click state. The rate $\Gamma_{\rm nc}$ changes
little across the merging point ($\Gamma_{\rm nc}\simeq0.45J$ on the
annihilation path at $r_0=0.5$): it is continuous with a continuous
derivative, and only its second derivative with respect to $\Delta$
diverges, as $(\Delta+2J)^{-1/2}$, on the side of the IDPs. Since both $\Gamma_{\rm nc}$ and
$\mathcal D$ are proportional to $\kappa$ at weak loss, a smaller loss rate
does not help. Observing the crossover requires $\ell\gtrsim1/k_*$ and
$t\gtrsim\ell/(\mathcal Dk_*)$, so that the number of repetitions grows, in
order of magnitude, as $\exp(\Gamma_{\rm nc}L\ell/\mathcal Dk_*)$. As for other entanglement transitions of
monitored
systems~\cite{gullansScalableProbesMeasurementinduced2020,ippolitiPostselectionfreeEntanglementDynamics2021,noelMeasurementinducedQuantumPhases2022,kohMeasurementinducedEntanglementPhase2023,hokeMeasurementinducedEntanglementTeleportation2023,garrattProbingPostmeasurementEntanglement2024},
 brute-force post-selection is realistic only for a few cells.

\subsection{\texorpdfstring{ Number variance and correlations}{Number variance and correlations}}
\label{sec:observables}

The same $\ell k_*$ crossover governs the fluctuations of the number of particles
$\hat N_A$ in the block.
Since the no-click state is Gaussian,
$\operatorname{Var}N_A=\sum_m\nu_m(1-\nu_m)$, where the sum runs over
all the eigenvalues of $C_A$, and within the
piecewise-constant approximation Eq.~\eqref{eq:numap} gives at once
\begin{equation}
 \delta V\equiv\operatorname{Var}N_A-V_{\rm m}(\ell)
 \simeq\frac{2T_0}{\pi^2}\,W(\ell k_*) ,
 \label{eq:sm-variance}
\end{equation}
with $V_{\rm m}$ the variance in the merged state at the same $\ell$ and $W$ of
Eq.~\eqref{eq:W}. The number fluctuations cross over from a constant to a
logarithm on the same scale as the entropy, and their coefficient drops
abruptly at the annihilation; the overlap enters only through the prefactor
$T_0=1-r_0^2$. On the annihilation path, at $\ell=1024$ and for
$0.3\le r_0\le0.95$, the deviation from Eq.~\eqref{eq:sm-variance} is between
$4\times10^{-4}$ and $7.4\times10^{-3}$ of the crossover term for
$1\le x\le32$.  
The residual $\delta V-(2T_0/\pi^2)W(\ell k_*)$ is linear in $k_*$ at small $k_*$ (with an $x$-independent leading coefficient); at larger $x$ and $r_0$, higher orders in $k_*$ become visible.
With loss, the snapshots with $N=L$ particles used
to post-select give the full counting statistics of $\hat N_A$ without a
click detector. 

\begin{figure*}[t]
 \centering
 \includegraphics{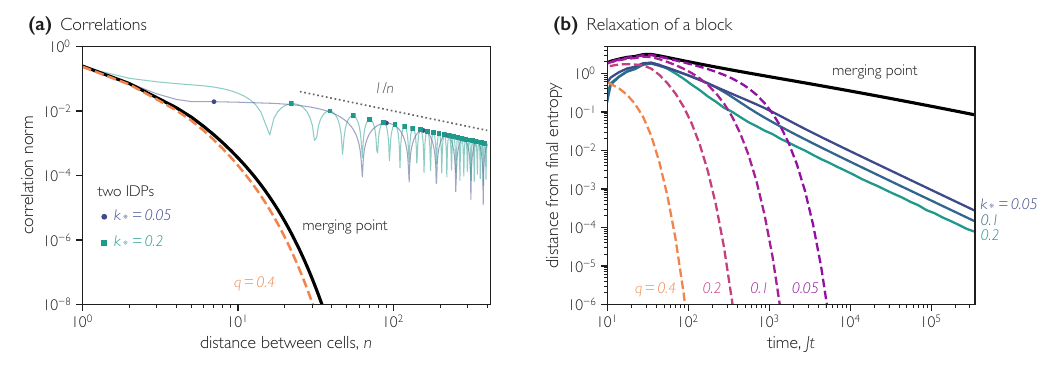}
 \caption{\textbf{Real-space correlations and relaxation of a block across the annihilation.}
 Parameters: annihilation path of Table~\ref{tab:paths} at $r_0=0.5$ ($J=\Omega=1$, $\eta=1/2$, $\theta=\pi/2$, $\kappa=\sqrt5/2$).
 \textbf{(a)}~Frobenius norm of the $2\times2$ correlation block between two cells at distance $n$ in the no-click state: with two IDPs ($k_*=0.05$, $0.2$; markers indicate envelope maxima), correlations decay as $1/n$ (dotted guide); at the merging point (solid black) and on the gapped side ($q=0.4$, dashed), they decay exponentially on the finite length $\xi_{\rm EP}\simeq2.9$ cells.
 \textbf{(b)}~Distance $|S(t)-S(\infty)|$ of the entropy of a block of $\ell=32$ cells from its steady value, starting from all lossless chain sites filled: algebraic $\propto1/t$ relaxation with two IDPs ($k_*=0.05$, $0.1$, $0.2$), slow relaxation at the merging point (solid black), and exponential relaxation on the gapped side ($q=0.05$--$0.4$, dashed; rate $4\mathcal Dq^2$ for small $q$).}
 \label{fig:relaxation}
\end{figure*}

Let $k_{\rm EP}$ be the complex momentum of the EP nearest the real axis. With the unit-cell spacing set to one, the associated length is $\xi_{\rm EP}=1/|\operatorname{Im}k_{\rm EP}|$. At the merging point for $r_0=0.5$, this gives $\xi_{\rm EP}\simeq2.9$ unit cells. On the side with two IDPs, the correlations between two cells at
distance $n$, measured by the Frobenius norm of the $2\times2$ block of
$C_A$ that couples them, decay as $|\sin(k_*n)|/n$, with amplitude $(2T_0)^{1/2}/\pi$, for $k_*\ll1$ and $n\gg\xi_{\rm EP}$ [the $1/n$ decay itself holds at every $k_*$; Fig.~\ref{fig:relaxation}(a)]; at the
merging point and beyond, they decay as $n^{-3/2}e^{-n/\xi_{\rm EP}}$.  Because the annihilation occurs away from an EP ($\kappa<2|t_0|$), this complex-momentum branch point of $P(k)$ never reaches the real axis, so $\xi_{\rm EP}$ stays finite across the merging: the imaginary gap sets a relaxation time, not a
correlation length. Finally, the jumps of the occupied
Bloch state, their overlap, and the cusp or kink left at an EP are
single-particle properties, measurable without the overhead of Eq.~\eqref{eq:p0}.

\subsection{Open chains}
\label{sec:app_physical-open}

Our results hold for a block of a ring or of an infinite chain. With flux, $\theta=\pi/2$, the spectrum of the periodic chain encloses a
region of the complex energy plane with winding number $+1$; the levels of
an open chain of $20$ to $80$ cells lie inside it, at a distance from the
periodic spectrum that does not shrink with the length, and the condition
number of the eigenvector matrix grows exponentially: the chain has a
non-Hermitian skin effect~\cite{bergholtzExceptionalTopologyNonHermitian2021}. On the side of the IDPs, the
no-click state of an open chain of $64$ cells, built from the $L$ slowest
modes,  differs from that of the infinite chain already for a central block of two cells (entropy $1.091$ against $1.340$ at $k_*=0.5$) and has a nonuniform
density. For longer chains this state is so sensitive that
double-precision results are not reliable: a random perturbation of
$\hat H_{\rm eff}$ of norm $10^{-12}J$ changes the entropy of two cells by
$0.04$ at $L=128$ and by $0.13$ at $L=256$.  In extended precision, this entropy varies irregularly with length, between $1.01$ and $1.18$ in the chains of $64$ to $256$ cells that we computed, with no sign of convergence to the value of the infinite chain.  By contrast, on the gapped side ($\Delta<-2J$) the central-block entropy of the open chain agrees with that of the infinite chain to four digits even with flux. Without flux ($\theta=0$), the chain is reciprocal, the spectral winding vanishes,  and the entropy of a central block of an open chain approaches that of the infinite chain as the chain grows: for two cells at $k_*=0.5$ and $\kappa=1.5J$, the difference oscillates with length, with an amplitude decreasing as $1/L$ and reaching about $3\times10^{-3}$ at $400$ cells.

\section{Numerical methods and convergence}
\label{app:numerics}

{Here we describe the two numerical tasks behind our results and quantify their accuracy. For the lattice models, we evaluate the Fourier blocks $P_n$ of the correlation matrix $C_A$ and diagonalize $C_A$ for blocks of the infinite chain. We use adaptive quadrature because $P(k)$ has jumps at the IDPs and varies rapidly near complex-momentum EPs. For the crossover function $G_r(x)$, we compute the eigenvalues $\gamma_m(x)$ of the smooth sine kernel directly. Across the tested cases, the observed error of the lattice entropies is below $10^{-9}$ for $\ell\le1024$ and grows with $\ell$ because of rounding, up to $1.6\times10^{-8}$ at $\ell=4096$, while $G_r(x)$ is accurate to $10^{-10}$ or better for $x\le400$.}

\subsection{Entropy of a block}

For given parameters we need the matrix blocks
$P_n=\int_{-\pi}^{\pi}\frac{dk}{2\pi}\,e^{ikn}P(k)$, $n=0,\dots,\ell-1$,
of Eq.~\eqref{eq:CA}.  For the sawtooth chain, the symbol $P(k)$ is evaluated in closed form from Eq.~\eqref{eq:app-u} with the root $\operatorname{Im}\lambda_k\ge0$. For the other models, $P(k)$ is constructed numerically as the Hermitian (orthogonal) projector onto the subspace spanned by the occupied right eigenvectors of $\mathcal H_k$. Since
$P(k)$ is discontinuous at the IDPs, and nearly singular close to an EP, we
do not use a uniform grid.
We first locate the \emph{breakpoints}: the zeros of
$\operatorname{Im}\lambda_k^2$ on the real axis (IDPs, or smooth
crossings), and the real parts of the zeros of $\lambda_k^2$ with
$|\operatorname{Im}k|<0.2$ in the complex $k$ plane (EPs of $\mathcal H_k$
at complex momentum). The circle is cut at the breakpoints, each arc is
divided into panels of width $\delta k=\min(0.004,6/\ell)$, the panels are
refined geometrically towards the two ends of the arc ($26$ levels with
ratio $1/2$), and on each panel we use a Gauss--Legendre rule with $N_{\rm GL}=20$ nodes~\cite{trefethenGaussQuadratureBetter2008,helsingCornerSingularitiesElliptic2008} (for the three-band model of Sec.~\ref{app:multiband}, the circle is cut at the two numerically located IDPs).

The Hermitian matrix $C_A$ ($2\ell\times2\ell$ for two bands) is then diagonalized, and the entropy follows from Eq.~\eqref{eq:CA}. At $\ell=1024$ (tested on the annihilation path at $r_0=0.5$ for $x=0,3,20$ and at $r_0=0.95$ for $x=3$), halving or doubling $\delta k$, varying $N_{\rm GL}$ between $12$ and $30$, or varying the refinement depth between $16$ and $40$ levels changes $S$ by at most $3.1\times10^{-10}$. An independent cross-check using a $2^{20}$-point FFT with the jumps subtracted analytically agrees within $6.5\times10^{-10}$.

\subsection{Sine-kernel spectrum}

The eigenvalues $\gamma_m(x)$ of Eq.~\eqref{eq:app-sine} are obtained with the Nystr\"om method~\cite{bornemannNumericalEvaluationFredholm2010}: the integral is replaced by a Gauss--Legendre rule
with $N_{\rm sk}=\max(60,\lfloor1.5x\rfloor+60)$ nodes $u_i$ and weights
$\varpi_i$ on $[0,x]$, and the symmetric matrix with elements
$\sqrt{\varpi_i}\,\sin(u_i-u_{i'})/[\pi(u_i-u_{i'})]\,\sqrt{\varpi_{i'}}$
(and $\varpi_i/\pi$ on the diagonal) is diagonalized. Since the kernel is
entire, the convergence in $N_{\rm sk}$ is exponential.

\end{document}